\documentclass[aip,jcp,reprint,amsmath,amssymb,superscriptaddress]{revtex4-2}
\usepackage[T1]{fontenc}
\usepackage[utf8]{inputenc}
\usepackage{lmodern}
\usepackage{amsmath,amssymb,bm,booktabs,threeparttable,xcolor}
\usepackage[version=4]{mhchem}
\usepackage{graphicx}
\usepackage[ruled,linesnumbered,vlined]{algorithm2e}
\usepackage{hyperref}
\hypersetup{colorlinks=true,linkcolor=blue!50!black,citecolor=blue!50!black,urlcolor=blue!50!black}

\allowdisplaybreaks
\AtBeginDocument{\raggedbottom}

\newcommand{\bra}[1]{\langle #1 |}
\newcommand{\ket}[1]{| #1 \rangle}
\newcommand{\Hpv}{\hat H_{\mathrm{PV}}}
\newcommand{\Epv}{E_{\mathrm{PV}}}
\newcommand{\dg}{\gamma^{(T)}}
\newcommand{\cG}{\mathcal G}

\newcommand{\SIpage}[1]{\shipout\vbox{\kern-1in\hbox{\kern-1in\makebox[\paperwidth]{\includegraphics[page=#1,height=\paperheight]{SI.pdf}}}}}
\AddToHook{enddocument/afterlastpage}{\hoffset=0pt\voffset=0pt
\SIpage{1}\SIpage{2}\SIpage{3}\SIpage{4}\SIpage{5}
\SIpage{6}\SIpage{7}\SIpage{8}\SIpage{9}\SIpage{10}
\SIpage{11}\SIpage{12}\SIpage{13}\SIpage{14}\SIpage{15}
\SIpage{16}}
\begin{document}
\title
{Analytic Orbital-Relaxed CCSD(T) One-Electron Properties\texorpdfstring{\\}{ } in a Relativistic Framework: Parity Violation in Chiral Molecules}

\author{Gabriele Fabbro}
\affiliation{Department of Chemistry, Norwegian University of Science and Technology, NO-7491 Trondheim, Norway}
\email{gabriele.fabbro@ntnu.no}

\begin{abstract}
We present analytic CCSD(T) one-electron properties, unrelaxed and orbital-relaxed, for relativistic Hamiltonians with
spin--orbit coupling built into the reference orbitals, implemented in the RELCCSD module of the DIRAC code for the Dirac--Coulomb and X2Cmmf
Hamiltonians. Orbital relaxation follows from one set of Z-vector equations. The implementation is validated against finite-field derivatives and, in the
non-relativistic limit, against an independent code. For the parity-violating energy $\Epv$ of \ce{H2O2}, the orbital relaxation of CCSD ($+1.1\%$) and the relaxed triples
correction ($-1.0\%$) are of the same size and opposite sign, and the unrelaxed triples correction ($-0.1\%$) is several
times smaller than the relaxed one; the relaxed CCSD(T) value agrees with the four-component finite-field result of Thyssen and co-workers to
0.1\%; for \ce{H2S2} their
CCSD and CCSD(T) values are 3.6\% and 0.6\% larger than ours, a difference that relaxation does not explain. For the \ce{H2X2} series
(X = O--Po) the relaxed triples correction reaches $-2.3\%$ (Po), QED, described by the Uehling and Flambaum--Ginges potentials, contributes $-1.1\%$ to $-2.3\%$ (Se--Po) and the orbital
relaxation of CCSD is at most 1.2\%. Against these coupled-cluster values, corrected for core correlation, the density functionals tested
previously overestimate $|\Epv|$ from S to Te, PBE0 by 11--14\% and the others by more.
\par\medskip\begin{center}\includegraphics[width=6cm]{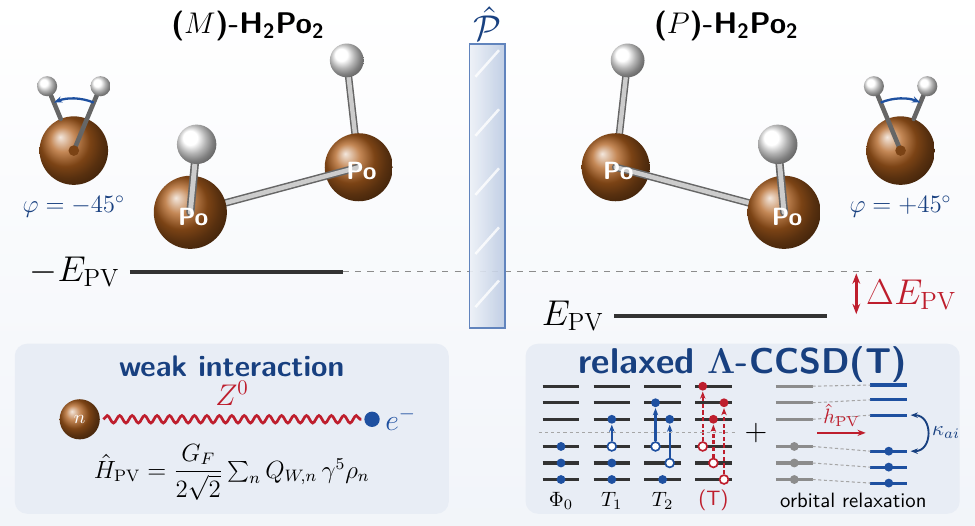}\end{center}
\end{abstract}
\maketitle

\section{Introduction}

Whether the weak interaction distinguishes the two enantiomers of a chiral molecule was first asked in connection with
biomolecular homochirality, the predominant use of L-amino acids in proteins and
D-sugars in nucleic acids.\cite{Yamagata1966,Berger2019} Parity violation, which is predicted to give the two enantiomers slightly different energies, is the
only known source of a chiral bias that does not depend on the environment, but it is only one of the proposed origins
of the initial enantiomeric excess. Others include asymmetric photolysis by circularly polarized light,\cite{Flores1977} possibly on interstellar
dust,\cite{Rubenstein1983,Bailey1998} which is consistent with the excess of the L enantiomer in some amino acids of carbonaceous
meteorites,\cite{Cronin1997} spin-polarized electrons from magnetic substrates,\cite{Rosenberg2008} chiral mineral
surfaces,\cite{Bonner1974,Hazen2001} and chance symmetry breaking amplified by autocatalysis\cite{Frank1953,Soai1995} or
by crystallization;\cite{Kondepudi1990,Viedma2005} these scenarios are reviewed in
Refs.~\citenum{Sallembien2022,Bonner1991}. Kondepudi and Nelson showed that a far-from-equilibrium autocatalytic
model could in principle amplify the parity-violating energy difference to homochirality,\cite{Kondepudi1985} but the
two amplifying processes tested, the Soai reaction and Viedma ripening, respond only to biases orders of magnitude larger, and no experiment
has found a bias attributable to it.\cite{Sallembien2022,Bonner2000}

Rein argued that parity-violating forces are short-ranged and act only in the immediate vicinity of the nuclei, so
that the energy difference between the enantiomers must be tiny.\cite{Rein1974} The dominant contribution comes from the weak neutral current: the
exchange of $Z^0$ bosons between electrons and nuclei gives the two enantiomers a small but non-zero energy
difference.\cite{Letokhov1975,Zeldovich1977,Hegstrom1980,Mason1984} This parity-violating (PV) energy difference is of order $10^{-19}$--$10^{-12}$~E$_h$ for small
molecules,\cite{Laerdahl1999,Sunaga2021} and it has not yet been observed.\cite{Quack2008,Berger2019,Quack2022} Proposed spectroscopic
experiments\cite{Ziskind2002,Darquie2010,Saleh2013,Cournol2019,Fiechter2022,Eduardus2023,Eduardus2026,Eduardus2026pt} depend on theory
twice: to select molecules and transitions where the effect is largest, and to interpret a measurement once it is made.
The predictions behind these proposals are typically made with density functional theory, and they are known to change in magnitude
and even in sign with the electronic-structure method.\cite{Saleh2013} Across functionals ranging from the local density approximation to
Hartree--Fock the mean deviations reach 30\% in some cases,\cite{Eduardus2026pt} and CAM-B3LYP*, the variant of CAM-B3LYP\cite{Yanai2004} optimized for PV calculations,\cite{Thierfelder2010} was
benchmarked against coupled-cluster data for main-group elements only,\cite{Eduardus2026pt} and it is now applied to
compounds of heavy transition metals such as helical osmocene.\cite{Eduardus2026} Vibrational effects beyond the single-mode approximation can be as large as the single-mode
shift itself.\cite{Rauhut2021,Bruck2023,Eduardus2026pt}
To bring the electronic part of this error budget down to a few per cent, one needs correlated wave-function reference
values that include heavy elements, and a way of obtaining them that is cheap enough to be repeated along vibrational
coordinates.

The PV energy $\Epv$ is the expectation value of a one-electron operator that couples the large and small components of
the wave function inside the nuclei. It vanishes in the non-relativistic limit, needs spin--orbit coupling to survive in a
closed-shell molecule,\cite{Hegstrom1980} and grows steeply with nuclear charge.\cite{Bouchiat1997,Laerdahl1999} Early calculations treated spin--orbit coupling as a perturbation of non-relativistic wave
functions.\cite{Hegstrom1980,Mason1984,Lazzeretti1997,Bakasov1998,Berger2000} It is now included variationally, with
four-component\cite{Laerdahl1999,Laerdahl2000,Schwerdtfeger2005,Bast2011} or quasi-relativistic two-component
Hamiltonians,\cite{Berger2005,Nahrwold2009,Gaul2020JCP} combined with Hartree--Fock (HF) or density functional theory.
The first
coupled-cluster values, CCSD and CCSD(T) for \ce{H2O2} and \ce{H2S2}, were obtained by Thyssen and co-workers by finite-field differentiation of four-component energies.\cite{Thyssen2000} For the heavier
homologues their finite differences became unreliable, and the authors called for analytic MBPT2 and CCSD(T)
densities.\cite{Thyssen2000} Finite-field CCSD and EOM-CCSD values of $\Epv$ for X = O to Te, in the ground and excited
states, were later obtained by Kuroda and co-workers with the X2Cmmf Hamiltonian.\cite{Kuroda2022PRA}
Thierfelder and co-workers used the same finite-field approach for the CCSD(T) atomic contributions to $\Epv$
of CHFClBr and fitted to those of Br and Cl the parameters of the CAM-B3LYP functional (CAM-B3LYP*).\cite{Thierfelder2010} The first analytic relativistic correlated values followed with the relaxed four-component MP2 density of van
Stralen and co-workers, which gave $\Epv$ for \ce{H2Se2} and \ce{H2Te2} and showed that freezing sub-valence shells can change
the correlation contribution by tens of per cent.\cite{vanStralen2005} In a one-component framework with the one-electron
spin--orbit operator and effective nuclear charges, Horn\'y and Quack obtained $\Epv$ from CCSD linear response and found that correlation moves the
torsion angle at which $\Epv$ of \ce{H2O2} changes sign, and with it the prediction of which enantiomer is the more
stable one near that angle.\cite{Horny2015}

Analytic CCSD expectation values with spin--orbit coupling were introduced in RELCCSD\cite{Visscher1995,Visscher1996} by Shee and
co-workers,\cite{Shee2016} and Sunaga and Saue used the same approach, in RELCCSD and in the ExaCorr
module,\cite{Pototschnig2021} to study the \ce{H2X2} series (X = O, S, Se, Te, Po) together with
effective QED potentials.\cite{Sunaga2021} Two limitations remained, and both were stated by the authors. First, the
expectation values are orbital-unrelaxed: they are the derivative of the CC energy with the HF spinors held fixed, whereas
finite-field calculations reoptimize the orbitals in the field. Relaxation was left out on the argument that the $T_1$
amplitudes already account for most of it;\cite{Salter1987,Shee2016} Shee and co-workers also noted that in four
components the orbital rotations include those between occupied and negative-energy spinors, and that frozen core
orbitals complicate relaxation for heavy elements.\cite{Shee2016} Rotations between frozen and correlated orbitals are,
however, part of non-relativistic CC gradients,\cite{Lee1991,Hald2003} of the relaxed four-component MP2 density of van
Stralen and co-workers,\cite{vanStralen2005} and of the X2CAMF-CCSD(T) gradients of Liu and co-workers.\cite{Liu2021} The comparison with the finite-field values of
Thyssen and co-workers showed a difference of about 1\% for \ce{H2O2}, but of 3.5\% for \ce{H2S2}, which Shee and co-workers
ascribed essentially to orbital relaxation.\cite{Shee2016} Second, triple excitations were not included. Shee and
co-workers noted that a definite benchmark would require an analytic CCSD(T) gradient,\cite{Shee2016} and Sunaga and Saue,
using the finite-field triples corrections of $-1.0\%$ (\ce{H2O2}) and $-2.5\%$ (\ce{H2S2}),\cite{Thyssen2000} pointed out
that triples may contribute at the per cent level and grow down the series.\cite{Sunaga2021} The Breit interaction, not
included in these studies, changes $\Epv$ of \ce{H2O2} by about 10\% through its spin--other-orbit term, with a relative
contribution that decreases down the series.\cite{Berger2008}

Outside the PV context, relaxed analytic CCSD and CCSD(T) derivatives have been routine in non-relativistic theory for
decades.\cite{Scheiner1987,Scuseria1991,Lee1991,Watts1993,Gauss1997,Hald2003} Their relativistic
extensions\cite{Cheng2014} treat spin--orbit coupling either not at all or only in the correlated
step,\cite{WangGauss2008,Guo2021,Cheng2011,ChengGauss2011SFX2C,Kirsch2019} or include it already in the reference orbitals within the
two-component X2C scheme with atomic mean-field spin--orbit integrals
(X2CAMF),\cite{Liu2018} for which relaxed CCSD(T) first derivatives are
available.\cite{Liu2021,Zhang2021,Chen2024,Zheng2022} Analytic four-component and X2Cmmf CC properties with spin--orbit
coupling in the reference, on the other hand, have remained unrelaxed,\cite{Shee2016,Sasmal2015,Talukdar2025,Fabbro2025} and so have the relativistic CC linear response functions of
Refs.~\citenum{Yuan2024} and \citenum{Chakraborty2025}. For the Dirac--Coulomb Hamiltonian and the
molecular mean-field X2C Hamiltonian (X2Cmmf), which reproduces the four-component HF energy and spinors,\cite{Sikkema2009}
no analytic CCSD(T) property has been available, relaxed or not.

This work closes that gap. We add to the $\Lambda$-CCSD code of RELCCSD the (T) contributions to the Lagrangian and the
orbital response, which give unrelaxed and relaxed CCSD(T) densities, the latter from a single set of Z-vector equations.
The equations are those of non-relativistic analytic gradient theory,\cite{Handy1984,Salter1989,Watts1993,Helgaker2000}
and Liu and co-workers noted that their spin--orbit CCSD(T) gradient formulation applies directly to the Dirac--Coulomb
Hamiltonian.\cite{Liu2021} Here we implement them for Kramers-unrestricted spinors in the double-group algebra of
RELCCSD, for the Dirac--Coulomb and X2Cmmf Hamiltonians, and apply them to parity violation, which gives the first
analytic relaxed coupled-cluster values of $\Epv$. For \ce{H2O2} we find that the orbital relaxation of CCSD is as
large as the relaxed triples correction, and that the orbital response to the (T) density is as large as the triples
correction itself. We also give relaxed CCSD(T) values for the whole \ce{H2X2} series, with QED for Se, Te and Po, whose
previous CCSD references were most likely computed with an inconsistent reference Fock matrix; this changes
the assessment of density functionals.
The aim of this work is not the most accurate value of $\Epv$ for these molecules, but to show that relaxed CCSD(T) values
can be obtained analytically and to compare them with the data available in the literature. The calculations therefore
use the basis sets, correlation spaces and Hamiltonians of the reference studies. Corrections that could be computed with
the same tools, from larger basis sets and correlation spaces or from the Gaunt interaction, are estimated in
Section~\ref{sec:budget} but not added to the final values; the only exception is the core increment, which is needed for
the comparison with all-electron DFT values.

The paper is organized as follows. Section~\ref{sec:theory} summarizes the theory, from the Hamiltonian to the relaxed
CCSD(T) density. Section~\ref{sec:impl} describes the implementation and Section~\ref{sec:comp} gives the computational
details.
Section~\ref{sec:results} presents validation tests and applications to parity violation, and closes with the sources of
uncertainty.

\section{Theory}\label{sec:theory}
Section~\ref{sec:theory_ham} introduces the Hamiltonians and their normal-ordered form, Section~\ref{sec:theory_cc} the
CCSD(T) energy, Section~\ref{sec:theory_unr} the unrelaxed CCSD(T) density obtained from the CC Lagrangian,
Section~\ref{sec:theory_relax} the orbital response, and Section~\ref{sec:theory_pv} the parity-violating operator and
the evaluation of $\Epv$.

\subsection{Relativistic Hamiltonians}\label{sec:theory_ham}
We start from the Dirac--Coulomb Hamiltonian\cite{Dirac1928,Saue2011}
\begin{equation}
\begin{gathered}
\hat H=\sum_i\hat h_D(i)+\sum_{i<j}\frac1{r_{ij}}+V_{NN},\\
\hat h_D=\beta' m c^2+c\,\bm\alpha\cdot\bm p+V_{eN},
\end{gathered}
\label{eq:HDC}
\end{equation}
where $\beta'=\beta-I_4$ refers the energies to the free-electron rest mass and $V_{eN}$ is the potential of finite
Gaussian nuclei.\cite{Visscher1997NUC} Because of its negative-energy solutions this Hamiltonian has no bound states.\cite{Brown1951}
We therefore use the no-pair approximation, in which the correlated step includes only the positive-energy HF
spinors.\cite{Sucher1980,Saue2011} The corresponding projectors, here those of the Fock operator,\cite{Mittleman1981} are not
unique.\cite{Almoukhalalati2016} The four-component spinors are expanded in large- and small-component basis sets
related by restricted kinetic balance\cite{StantonHavriliak1984,Visscher1991} and determined by HF.\cite{Saue1999,DIRAC2020}

For the correlated step it is often convenient to work in two components. In the exact two-component (X2C)
approach\cite{Kutzelnigg2005,Ilias2007,Saue2011} the positive- and negative-energy solutions of a one-particle operator are
decoupled exactly. In the molecular mean-field variant (X2Cmmf)\cite{Sikkema2009} the operator is the converged
four-component Fock matrix, so the two-component Fock operator reproduces the HF energy and positive-energy spinors
exactly, and the correlated calculation uses untransformed Coulomb integrals over the two-component spinors. Only the
picture change of the fluctuation potential is neglected. Property operators are transformed with the
same decoupling matrix.\cite{Sikkema2009} Leading QED effects are included through effective potentials added to $V_{eN}$, the Uehling
potential\cite{Uehling1935} for vacuum polarization and the Flambaum--Ginges\cite{Flambaum2005} potential for the electron
self-energy, as implemented in DIRAC.\cite{Sunaga2022}

In second quantization the no-pair approximation restricts the creation and annihilation operators
to the $n$ positive-energy spinors. In the four-component case the electronic Hamiltonian is then
\begin{equation}
\hat H=\sum_{pq}h_{pq}\,a_p^\dagger a_q+\frac14\sum_{pqrs}V^{pq}_{rs}\,a_p^\dagger a_q^\dagger a_s a_r,
\label{eq:H2q}
\end{equation}
with antisymmetrized two-electron integrals $V^{pq}_{rs}=\langle pq|rs\rangle-\langle pq|sr\rangle$. Occupied spinors are
labelled $i,j,k,\dots$, virtual spinors $a,b,c,\dots$, and general spinors $p,q,r,s$. The Fock matrix is
$F_{pq}=h_{pq}+\sum_iV^{pi}_{qi}$; for canonical HF spinors it is diagonal, $F_{pq}=\varepsilon_p\delta_{pq}$.
Relative to the HF determinant $\Phi_0$ the Hamiltonian takes the normal-ordered form\cite{Shavitt2009,Sikkema2009}
\begin{equation}
\begin{split}
\hat H&=E_{\mathrm{HF}}+\hat H_N,\\
\hat H_N&=\sum_{pq}F_{pq}\,\{a_p^\dagger a_q\}+\frac14\sum_{pqrs}V^{pq}_{rs}\,\{a_p^\dagger a_q^\dagger a_s a_r\},
\end{split}
\label{eq:HN}
\end{equation}
where the braces denote normal ordering with respect to $\Phi_0$. The X2Cmmf Hamiltonian is defined directly in this
normal-ordered form:\cite{Sikkema2009} $F_{pq}$ is the two-component Fock matrix obtained by exact decoupling of the
converged four-component one, so that $F_{pq}=\varepsilon_p\delta_{pq}$ with the four-component HF orbital energies, and
$V^{pq}_{rs}$ are the untransformed Coulomb integrals over the two-component spinors.

\subsection{CCSD and CCSD(T)}\label{sec:theory_cc}
The coupled-cluster wave
function\cite{Coester1958,Coester1960,Cizek1966,Shavitt2009} is
\begin{equation}
\ket{\mathrm{CC}}=\exp(\hat T)\ket{\Phi_0},\qquad \hat T=\sum_\mu t_\mu\,\hat\tau_\mu ,
\end{equation}
where $t_\mu$ and $\hat\tau_\mu$ are cluster amplitudes and excitation operators and $\Phi_0$ is the HF determinant. For
CCSD,\cite{Purvis1982} $\hat T=\hat T_1+\hat T_2$ with
\begin{equation}
\hat T_1=\sum_{ia}t_i^a\,a_a^\dagger a_i,\qquad
\hat T_2=\frac14\sum_{ijab}t_{ij}^{ab}\,a_a^\dagger a_b^\dagger a_j a_i .
\end{equation}
With the similarity-transformed normal-ordered Hamiltonian $\hat{\bar H}=\exp(-\hat T)\hat H_N\exp(\hat T)$ the
energy and amplitude equations are\cite{Crawford2000,Bartlett2007,Fabbro2025}
\begin{align}
E_{\mathrm{CCSD}}&=\bra{\Phi_0}\hat{\bar H}\ket{\Phi_0},
\label{eq:Eccsd}\\
0&=\bra{\Phi_\mu}\hat{\bar H}\ket{\Phi_0},
\label{eq:cc}
\end{align}
for all singly and doubly excited determinants $\Phi_\mu$; $E_{\mathrm{CCSD}}$ is the correlation energy, and the total
energy is $E_{\mathrm{HF}}+E_{\mathrm{CCSD}}$.

CCSD lacks the connected triple excitations, which first enter the energy at fourth order of perturbation theory and
are needed for chemical accuracy.\cite{Urban1985,Bartlett2007} The CCSD(T) method of Raghavachari and
co-workers\cite{Raghavachari1989} adds them non-iteratively: $E_{(T)}$ is the fourth-order energy of the connected
triples, evaluated with the converged CCSD doubles amplitudes, plus the fifth-order term that couples them to the
singles.\cite{Raghavachari1989,Bartlett1990,Stanton1997} Its cost scales as $o^3v^4$, once, against $o^2v^4$ per CCSD
iteration, for $o$ occupied and $v$ virtual spinors. We use the formulation of Watts, Gauss and
Bartlett\cite{Watts1993} in the spin-orbital form of Deegan and Knowles,\cite{Deegan1994} as implemented for
Kramers-unrestricted spinors in RELCCSD by Visscher, Lee and Dyall,\cite{Visscher1996}
\begin{align}
N_{ijk}^{abc}&=P(i/jk)\,P(a/bc)\nonumber\\*
&\quad\times\Big[\sum_e t_{jk}^{ae}\,V^{bc}_{ei}-\sum_m t_{im}^{bc}\,V^{ma}_{jk}\Big],
\label{eq:N}\\
U_{ijk}^{abc}&=P(i/jk)\,P(a/bc)\Big[t_i^a\,V^{bc}_{jk}+F_{ai}\,t_{jk}^{bc}\Big],
\label{eq:V3}\\
E_{(T)}&=\frac1{36}\sum_{ijkabc}D_{ijk}^{abc}\,t_{ijk}^{abc}t_{ijk}^{abc}
+\frac1{36}\sum_{ijkabc}t_{ijk}^{abc}U_{ijk}^{abc},
\label{eq:ET}
\end{align}
with the triples amplitudes, the denominators and the permutation operator
\begin{equation}
\begin{gathered}
t_{ijk}^{abc}=\frac{N_{ijk}^{abc}}{D_{ijk}^{abc}},\\
D_{ijk}^{abc}=F_{ii}+F_{jj}+F_{kk}-F_{aa}-F_{bb}-F_{cc},\\
P(p/qr)\,g(p,q,r)=g(p,q,r)-g(q,p,r)-g(r,q,p).
\end{gathered}
\label{eq:tD}
\end{equation}
The $F_{ai}$ term in Eq.~\eqref{eq:V3} vanishes for a canonical HF
reference, but its derivative with respect to a perturbation of the Fock operator does not.\cite{Watts1993,Deegan1994}
For a general Fock matrix we use the orbital-invariant form of Watts, Gauss and Bartlett,\cite{Watts1993}
\begin{equation}
\begin{split}
D_{ijk}^{abc}\,t_{ijk}^{abc}&=N_{ijk}^{abc}-P(i/jk)\sum_{m\neq i}F_{mi}\,t_{mjk}^{abc}\\
&\quad+P(a/bc)\sum_{e\neq a}F_{ae}\,t_{ijk}^{ebc},
\end{split}
\label{eq:tinv}
\end{equation}
with $E_{(T)}=\frac1{36}\sum_{ijkabc}\big(N_{ijk}^{abc}+U_{ijk}^{abc}\big)t_{ijk}^{abc}$, which for canonical orbitals
reduces to Eqs.~\eqref{eq:ET} and \eqref{eq:tD}.

\subsection{Unrelaxed properties from the CC Lagrangian}\label{sec:theory_unr}
A first-order property is the derivative of the energy at $\epsilon=0$ for the perturbed Hamiltonian
\begin{equation}
\hat H(\epsilon)=\hat H+\epsilon\,\hat H_X,\qquad \hat H_X=\sum_{pq}h_{X;pq}\,a_p^\dagger a_q .
\label{eq:Heps}
\end{equation}
Because the CC energy is not variational in the amplitudes, the Hellmann--Feynman theorem\cite{Hellmann1937,Feynman1939} cannot be applied to it
directly: its derivative with respect to $\epsilon$ would require the response of the amplitudes to the perturbation,
which is expensive to compute and would have to be recomputed for every perturbation. We therefore introduce the
Lagrangian\cite{Helgaker1988,Helgaker1989,Koch1990,Christiansen1998,Salter1989,Shee2016}
\begin{equation}
\begin{split}
L(\epsilon,\bm t,\bm\lambda)&=\bra{\Phi_0}\hat{\bar H}\ket{\Phi_0}+\sum_\mu\lambda_\mu\,\bra{\Phi_\mu}\hat{\bar H}\ket{\Phi_0}\\
&=\bra{\Phi_0}(1+\hat\Lambda)\,\hat{\bar H}\ket{\Phi_0},\qquad \hat\Lambda=\sum_\mu\lambda_\mu\,\hat\tau_\mu^\dagger ,
\end{split}
\label{eq:L}
\end{equation}
where $\hat{\bar H}$ is built from $\hat H(\epsilon)$. For CCSD $\hat\Lambda=\hat\Lambda_1+\hat\Lambda_2$ with
\begin{equation}
\hat\Lambda_1=\sum_{ia}\lambda^i_a\,a_i^\dagger a_a,\qquad
\hat\Lambda_2=\frac14\sum_{ijab}\lambda^{ij}_{ab}\,a_i^\dagger a_j^\dagger a_b a_a .
\end{equation}
$L$ is made stationary with respect to the amplitudes and the multipliers, which gives
\begin{equation}
\begin{gathered}
\frac{\partial L}{\partial\lambda_\mu}=\bra{\Phi_\mu}\hat{\bar H}\ket{\Phi_0}=0,\\
\frac{\partial L}{\partial t_\mu}=\bra{\Phi_0}(1+\hat\Lambda)\big[\hat{\bar H},\hat\tau_\mu\big]\ket{\Phi_0}=0 .
\end{gathered}
\label{eq:stat}
\end{equation}
The first condition gives back the amplitude equations, Eq.~\eqref{eq:cc}; the second gives the linear $\Lambda$ equations,
which are solved once at $\epsilon=0$, whatever the perturbation.\cite{Handy1984,Adamowicz1984,Salter1989} They define the
left state $\bra{\Psi_L}=\bra{\Phi_0}(1+\hat\Lambda)$, with $\ket{\Psi_R}=\ket{\Phi_0}$.\cite{Shee2016} Since $L=E_{\mathrm{CCSD}}$ when the
amplitude equations hold and $L$ is stationary in $\bm t$ and $\bm\lambda$, $\mathrm dE/\mathrm d\epsilon=\partial
L/\partial\epsilon$, and with the spinors held fixed the generalized Hellmann--Feynman
theorem gives the orbital-unrelaxed property\cite{Salter1989,Helgaker2000}
\begin{equation}
\begin{gathered}
\frac{\mathrm dE}{\mathrm d\epsilon}\bigg|_{\epsilon=0}=\sum_{pq}h_{X;pq}\,\gamma_{pq},\\
\gamma_{pq}=\bra{\Psi_L}\exp(-\hat T)\,a_p^\dagger a_q\,\exp(\hat T)\ket{\Psi_R}.
\end{gathered}
\label{eq:prop}
\end{equation}
The blocks of $\gamma$ in terms of $\bm t$ and $\bm\lambda$ are given in Appendix~\ref{app:gamma}. The
density is not Hermitian, and the expectation value is computed with its symmetrized form
$\frac12\big(\gamma_{pq}+\gamma_{qp}^*\big)$,\cite{Fabbro2025} which is the density used throughout.

For CCSD(T) the energy is
\begin{equation}
E_{\mathrm{CCSD(T)}}=E_{\mathrm{CCSD}}+E_{(T)},
\label{eq:ECCSDT}
\end{equation}
with $E_{(T)}$ of Eq.~\eqref{eq:ET}. $E_{(T)}$ is an explicit function of $t_1$, $t_2$, the integrals and the
Fock matrix,\cite{Scuseria1991,Lee1991,Watts1993,Hald2003} and the CCSD(T) Lagrangian is the CCSD(T) energy plus the
CCSD amplitude equations multiplied by the multipliers,
\begin{equation}
\begin{split}
L_{\mathrm{CCSD(T)}}(\epsilon,\bm t,\bm\lambda)&=E_{\mathrm{CCSD(T)}}+\sum_\mu\lambda_\mu\,\bra{\Phi_\mu}\hat{\bar H}\ket{\Phi_0}\\
&=L(\epsilon,\bm t,\bm\lambda)+E_{(T)}(\epsilon,\bm t),
\end{split}
\label{eq:LT}
\end{equation}
with $L$ of Eq.~\eqref{eq:L}. Stationarity in $\bm\lambda$ gives the unchanged amplitude equations, while stationarity in
the amplitudes now gives $\Lambda$ equations with inhomogeneous terms,
\begin{equation}
\begin{gathered}
\frac{\partial L_{\mathrm{CCSD(T)}}}{\partial t_\mu}=\bra{\Phi_0}(1+\hat\Lambda)\big[\hat{\bar H},\hat\tau_\mu\big]\ket{\Phi_0}+\Xi_\mu=0,\\
\Xi_\mu=\frac{\partial E_{(T)}}{\partial t_\mu}.
\end{gathered}
\label{eq:LamT}
\end{equation}
The source term $\Xi_\mu$ is the only change: the matrix of the $\Lambda$ equations is that of CCSD, and since $E_{(T)}$
is linear in $t_1$ and quadratic in $t_2$, $\Xi_\mu$ depends only on the converged amplitudes and is computed once, in the
same loop over triples as $E_{(T)}$. Through $\Xi_\mu$ the multipliers, and hence the density, contain the response of
the triples energy to the singles and doubles amplitudes. The triples quantities
enter through the intermediates $t_{ijk}^{abc}$ and $U_{ijk}^{abc}$ of Eqs.~\eqref{eq:V3} and \eqref{eq:ET} and
\begin{equation}
Y_{ijk}^{abc}=2t_{ijk}^{abc}+\frac{U_{ijk}^{abc}}{D_{ijk}^{abc}},
\label{eq:YZ}
\end{equation}
in terms of which the source terms are\cite{Watts1993,Scuseria1991,Lee1991}
\begin{align}
\Xi^i_a&=\frac14\sum_{jkbc}t_{ijk}^{abc}\,V^{bc}_{jk},
\label{eq:Xa}\\
\Xi^{ij}_{ab}&=\frac12\sum_{kef}\Big[Y_{kij}^{aef}V^{ef}_{bk}-Y_{kij}^{bef}V^{ef}_{ak}\Big]\nonumber\\*
&\quad-\frac12\sum_{ekl}\Big[Y_{ikl}^{eab}V^{je}_{kl}-Y_{jkl}^{eab}V^{ie}_{kl}\Big].
\label{eq:Xab}
\end{align}
Since $U$ depends on $t_2$ also through its $F_{ai}$ term, $\Xi^{ij}_{ab}$ contains a further contribution proportional
to $\sum_{kc}F_{ck}t_{ijk}^{abc}$. It vanishes for a canonical HF reference, where $F_{ck}=0$, and is omitted;
the derivative of $F_{ck}$ with respect to the perturbation does not vanish and contributes to $\dg_{ai}$ below.

Besides the amplitudes, $E_{(T)}$ depends explicitly on the Fock matrix, through the triples amplitudes of
Eq.~\eqref{eq:tinv} and the $F_{ai}$ term of Eq.~\eqref{eq:V3}. With the spinors held fixed, the perturbation of
Eq.~\eqref{eq:Heps} changes the Fock matrix by $\partial F_{pq}/\partial\epsilon=h_{X;pq}$, so this dependence adds to
the property the term $\sum_{pq}h_{X;pq}\dg_{pq}$, with $\dg_{pq}=\partial E_{(T)}/\partial F_{pq}$ at fixed
amplitudes.\cite{Watts1993}
It is a correction to the one-particle density that requires no further equations. Eq.~\eqref{eq:tinv} gives its
occupied--occupied and virtual--virtual blocks and the $F_{ai}$ term its virtual--occupied block,\cite{Watts1993,Hald2003}
\begin{align}
\dg_{ij}&=-\frac1{12}\sum_{klabc}\tilde t_{jkl}^{abc}\,t_{ikl}^{abc},\qquad
\dg_{ab}=\frac1{12}\sum_{ijkcd}\tilde t_{ijk}^{acd}\,t_{ijk}^{bcd},
\label{eq:dgdiag}\\
\tilde t_{ijk}^{abc}&=t_{ijk}^{abc}+\frac{U_{ijk}^{abc}}{D_{ijk}^{abc}},\nonumber\\
\dg_{ai}&=\frac14\sum_{jkbc}t_{ijk}^{abc}\,t_{jk}^{bc}
\label{eq:dgai}
\end{align}
for real quantities. The complex form of all (T) quantities, which is the one implemented, is given
in Section~S2 of the supplementary material. The unrelaxed CCSD(T) property is
\begin{equation}
\frac{\mathrm dE}{\mathrm d\epsilon}\bigg|_{\epsilon=0}
=\sum_{pq}h_{X;pq}\big(\gamma_{pq}[\bm\lambda']+\dg_{pq}\big),
\label{eq:master}
\end{equation}
where $\gamma[\bm\lambda']$ is the density of Eq.~\eqref{eq:prop} evaluated with the multipliers $\bm\lambda'$ of
Eq.~\eqref{eq:LamT}, and $\dg$ is symmetrized like $\gamma$.

\subsection{Orbital relaxation}\label{sec:theory_relax}
When the field is switched on in a finite-field calculation, the HF equations are solved again and the spinors change.
The relaxed property is the total derivative of the CC energy including this change. To make it accessible analytically,
we parametrize the spinors by a unitary transformation,\cite{Helgaker2000}
\begin{equation}
\tilde a_p^\dagger=e^{\hat\kappa}a_p^\dagger e^{-\hat\kappa},\qquad
\hat\kappa=\sum_{pq}\kappa_{pq}\,a_p^\dagger a_q,\qquad \kappa_{qp}=-\kappa_{pq}^*,
\label{eq:kappa}
\end{equation}
and the annihilators transform accordingly. To first order
$\tilde a_p^\dagger=a_p^\dagger+\sum_q\kappa_{qp}\,a_q^\dagger$, so that
$\tilde\varphi_q=\varphi_q+\sum_p\kappa_{pq}\varphi_p+O(\kappa^2)$. Only first derivatives at $\bm\kappa=0$ are
needed; to first order in $\bm\kappa$ the rotation changes the one- and two-electron integrals linearly in $\bm\kappa$,
$h_{pq}\to\tilde h_{pq}$ and $V^{pq}_{rs}\to\tilde V^{pq}_{rs}$ (supplementary material, Eqs.~(S12) and (S13)),
and the Fock matrix becomes $\tilde F_{pq}=\tilde h_{pq}+\sum_i\tilde V^{pi}_{qi}$. We then add to the Lagrangian the
conditions that the perturbed spinors fulfil.\cite{Helgaker1989,Koch1990,Christiansen1998} These are the Brillouin
conditions $F_{ai}=0$ and, for CCSD(T), the canonical conditions $F_{ij}=0$ ($i\neq j$) and $F_{ab}=0$ ($a\neq b$)
between non-degenerate spinors,\cite{Lee1991,Watts1993,Hald2003,Liu2021} whose multipliers carry the dependence of
$E_{(T)}$ on these Fock elements. The CCSD energy is invariant to occupied--occupied and virtual--virtual
rotations,\cite{Salter1989} and the canonical conditions are not needed. With the
multipliers $\bar\kappa_{ai}$ of the Brillouin conditions and $\zeta_{pq}$ of the canonical conditions, the Lagrangian $L(\epsilon,\bm t,\bm\lambda,\bm\kappa,\bar{\bm\kappa},\bm\zeta)$ is
\begin{equation}
\begin{split}
L={}&L_{\mathrm{CC}}(\bm\kappa)
+\sum_{ai}\Big(\bar\kappa_{ai}\tilde F_{ai}+\bar\kappa_{ai}^*\tilde F_{ia}\Big)\\
&+\sum_{i>j}\Big(\zeta_{ij}\tilde F_{ij}+\zeta_{ij}^*\tilde F_{ji}\Big)
+\sum_{a>b}\Big(\zeta_{ab}\tilde F_{ab}+\zeta_{ab}^*\tilde F_{ba}\Big),
\end{split}
\label{eq:Lrel}
\end{equation}
where $L_{\mathrm{CC}}(\bm\kappa)$ is, for CCSD, the Lagrangian of Eq.~\eqref{eq:L} with the full Hamiltonian
$\hat H(\bm\kappa)$ built from the rotated integrals,
\begin{equation}
L_{\mathrm{CC}}(\bm\kappa)=\bra{\Phi_0}(1+\hat\Lambda)\exp(-\hat T)\,\hat H(\bm\kappa)\exp(\hat T)\ket{\Phi_0},
\label{eq:LCCk}
\end{equation}
and, for CCSD(T), that of Eq.~\eqref{eq:LT}, which adds $E_{(T)}(\bm\kappa)$. The first sum contains the HF conditions; the last two sums
appear only for CCSD(T). The Lagrangian of Eq.~\eqref{eq:Lrel} is stationary with respect to all five sets of parameters,
\begin{align}
\frac{\partial L}{\partial\bm\lambda}&=\bm 0,\label{eq:sr1}\\
\frac{\partial L}{\partial\bm t}&=\bm 0,\label{eq:sr2}\\
\frac{\partial L}{\partial\bar{\bm\kappa}}&=\bm 0,\label{eq:sr3}\\
\frac{\partial L}{\partial\bm\zeta}&=\bm 0,\label{eq:sr4}\\
\frac{\partial L}{\partial\bm\kappa}&=\bm 0,\label{eq:sr5}
\end{align}
all evaluated at $\bm\kappa=0$. Equations~\eqref{eq:sr1} and \eqref{eq:sr2} are the amplitude and $\Lambda$ equations, Eqs.~\eqref{eq:cc} and
\eqref{eq:LamT}, unchanged because the constraints do not depend on $\bm t$ and $\bm\lambda$. Equations~\eqref{eq:sr3}
and \eqref{eq:sr4} are the Brillouin and canonical conditions, which the canonical HF spinors fulfil at $\bm\kappa=0$.
Equation~\eqref{eq:sr5} determines the orbital multipliers: its occupied--occupied and virtual--virtual components give
$\bm\zeta$ and its occupied--virtual components the Z-vector equations for $\bar{\bm\kappa}$ (see below). At the
stationary point $\mathrm dE/\mathrm d\epsilon=\partial L/\partial\epsilon$, which gives the relaxed density.

To differentiate $L_{\mathrm{CC}}$ with respect to $\bm\kappa$ we write it in terms of the one- and two-particle
densities,
\begin{equation}
L_{\mathrm{CC}}=\sum_{pq}h_{pq}\,\gamma_{pq}+\frac14\sum_{pqrs}V^{pq}_{rs}\,\Gamma^{rs}_{pq},
\label{eq:Ldens}
\end{equation}
with $\gamma_{pq}$ of Eq.~\eqref{eq:prop} and
\begin{equation}
\Gamma^{rs}_{pq}=\bra{\Psi_L}\exp(-\hat T)\,a_p^\dagger a_q^\dagger a_s a_r\,\exp(\hat T)\ket{\Psi_R},
\label{eq:Gamma}
\end{equation}
and split both into an HF part, a separable part (products of HF and correlation one-particle densities) and, for
$\Gamma$, a non-separable part $\Gamma^{\rm ns}$, which is non-zero only when all four indices belong to correlated
spinors. With the occupation numbers $n_p$ (1 for occupied, 0 for virtual spinors),
\begin{gather}
\gamma_{pq}=\gamma^0_{pq}+\gamma^{\rm c}_{pq},\qquad \gamma^0_{pq}=n_p\delta_{pq},
\label{eq:gsplit}\\
\begin{split}
\Gamma^{rs}_{pq}={}&\underbrace{\gamma^0_{pr}\gamma^0_{qs}-\gamma^0_{ps}\gamma^0_{qr}}_{\text{HF}}+\Gamma^{{\rm ns},rs}_{pq}\\
&+\underbrace{\gamma^0_{pr}\gamma^{\rm c}_{qs}+\gamma^{\rm c}_{pr}\gamma^0_{qs}-\gamma^0_{ps}\gamma^{\rm c}_{qr}
-\gamma^{\rm c}_{ps}\gamma^0_{qr}}_{\text{separable}},
\end{split}
\label{eq:Gsplit}
\end{gather}
Inserting
Eqs.~\eqref{eq:gsplit}--\eqref{eq:Gsplit} gives the density form of the normal-ordered Hamiltonian $\hat H_N$ of Eq.~\eqref{eq:HN},
\begin{equation}
L_{\mathrm{CC}}=E_{\mathrm{HF}}+\sum_{pq}F_{pq}\,\gamma^{\rm c}_{pq}+\frac14\sum_{pqrs}V^{pq}_{rs}\,\Gamma^{{\rm ns},rs}_{pq},
\label{eq:Lsep}
\end{equation}
in which the HF and separable parts enter only through $E_{\mathrm{HF}}$ and the Fock matrix.

The derivative of $L_{\mathrm{CC}}$ with respect to $\kappa_{xy}$ at $\bm\kappa=0$ is the orbital gradient, which we denote
$\cG_{xy}$. Differentiating the three terms of Eq.~\eqref{eq:Lsep} with the rotated integrals gives, for a
canonical HF reference,
\begin{equation}
\begin{split}
\cG_{xy}&=\frac{\partial L_{\mathrm{CC}}}{\partial\kappa_{xy}}\bigg|_{\bm\kappa=0}\\
&=(\varepsilon_x-\varepsilon_y)\,\gamma^{\rm c}_{xy}+I_{xy}-I^*_{yx}+(n_y-n_x)\,G_{yx},
\end{split}
\label{eq:grad}
\end{equation}
with
\begin{equation}
I_{xy}=\frac12\sum_{prs}V^{pr}_{xs}\,\Gamma^{{\rm ns},ys}_{pr},\qquad
G_{pq}=\sum_{rs}V^{pr}_{qs}\,\gamma^{\rm c}_{rs}.
\label{eq:I}
\end{equation}
$E_{\mathrm{HF}}$ does not contribute, since its gradient is the Brillouin condition. The derivation follows the density-matrix formulation of
analytic gradient theory.\cite{Salter1989,Gauss1997,Helgaker2000}

In the implementation, $\Gamma^{\rm ns}$ is formed one block at a time in closed form from $t_1$, $t_2$, $\lambda_1$,
$\lambda_2$ and $\tau_{ij}^{ab}=t_{ij}^{ab}+t_i^at_j^b-t_i^bt_j^a$, and each block is contracted with the corresponding
integrals as soon as it is formed, which gives $I_{xy}$ of Eq.~\eqref{eq:I}. The six symmetry-distinct blocks, the
intermediates that factorize them and the resulting expressions for $I_{xy}$ are given in Appendix~\ref{app:gamma},
Eqs.~\eqref{eq:Mmn}--\eqref{eq:Ixa}. We use the densities of Gauss and co-workers,\cite{Gauss1991} rearranged for convenience
(Appendix~\ref{app:gamma}): the one-particle density in the form of Shee and co-workers,\cite{Shee2016} who follow
Ref.~\citenum{Gauss1991} for the $\Lambda$ equations, and the two-particle density of Ref.~\citenum{Gauss1991}. These blocks and the
integral classes that RELCCSD already holds are all that is needed.

For CCSD(T) the densities include the (T) parts. $\gamma^{\rm c}$ contains $\dg_{ii}$, $\dg_{aa}$ and $\dg_{ai}$ of
Eqs.~\eqref{eq:dgdiag} and \eqref{eq:dgai}, both in the first and in the last term of Eq.~\eqref{eq:grad}; $\dg_{ij}$
($i\neq j$) and $\dg_{ab}$ ($a\neq b$) enter through $\bm\zeta$. $\Gamma^{\rm ns}$ receives contributions in
the three blocks whose integrals appear in $E_{(T)}$,\cite{Watts1993,Hald2003}
\begin{equation}
\begin{aligned}
\Gamma^{(T),ei}_{bc}&=\frac14\sum_{jka}Y_{ijk}^{abc}t_{jk}^{ae},\\
\Gamma^{(T),jk}_{ma}&=-\frac14\sum_{ibc}Y_{ijk}^{abc}t_{im}^{bc},\\
\Gamma^{(T),jk}_{bc}&=\frac12\sum_{ia}t_{ijk}^{abc}t_i^a,
\end{aligned}
\label{eq:GT}
\end{equation}
which are accumulated in the triples loop and added to the $ovvv$, $ooov$ and $oovv$ blocks of
Eqs.~\eqref{eq:Govvv}, \eqref{eq:Gooov} and \eqref{eq:Goovv} before the contraction (complex form: supplementary material, Section~S2).

Setting to zero the derivatives of Eq.~\eqref{eq:Lrel} with respect to $\kappa_{ij}$ and $\kappa_{ab}$ gives the
occupied--occupied and virtual--virtual multipliers, which do not couple to the occupied--virtual rotations and are
obtained directly,
\begin{equation}
\zeta_{ij}=-\frac{\cG_{ij}}{\varepsilon_i-\varepsilon_j},\qquad \zeta_{ab}=-\frac{\cG_{ab}}{\varepsilon_a-\varepsilon_b},
\label{eq:zoo}
\end{equation}
for non-degenerate pairs.\cite{Gauss1997,Liu2021} For degenerate pairs $\cG_{ij}=0$ and the condition is dropped; pairs
with $|\varepsilon_p-\varepsilon_q|<10^{-6}$~E$_h$ are treated as degenerate. In the $C_2$ double group used here the
two members of a Kramers pair belong to different irreps, so the threshold acts only on accidental near-degeneracies, for
which $\cG_{ij}$ is proportional to the gap and $\zeta_{ij}$ stays finite (supplementary material, Sections~S1.1 and
S4.4). The
derivatives with respect to $\kappa_{bj}$ give the Z-vector equations\cite{Handy1984} for the occupied--virtual multipliers,
\begin{equation}
\begin{split}
(\varepsilon_b-\varepsilon_j)\,\bar\kappa_{bj}&+\sum_{ai}\Big(V^{aj}_{ib}\,\bar\kappa_{ai}+V^{ij}_{ab}\,\bar\kappa^*_{ai}\Big)\\
&=-\cG_{bj}-\sum_{kl}V^{jk}_{bl}\,\zeta_{kl}-\sum_{cd}V^{jc}_{bd}\,\zeta_{cd}.
\end{split}
\label{eq:Z}
\end{equation}
In matrix form, Eq.~\eqref{eq:Z} and its complex conjugate read
\begin{equation}
\begin{gathered}
\begin{pmatrix}\mathbf A & \mathbf B\\ \mathbf B^* & \mathbf A^*\end{pmatrix}
\begin{pmatrix}\bar{\bm\kappa}^*\\ \bar{\bm\kappa}\end{pmatrix}
=-\begin{pmatrix}\bm\eta^*\\ \bm\eta\end{pmatrix},\\
A_{bj,ai}=(\varepsilon_b-\varepsilon_j)\delta_{ab}\delta_{ij}+V^{bi}_{ja},\qquad B_{bj,ai}=V^{ba}_{ji},
\end{gathered}
\label{eq:Zmat}
\end{equation}
where $\bm\eta$ collects the right-hand side of Eq.~\eqref{eq:Z} with the opposite sign, i.e.\ the orbital gradient
augmented by the response of the Fock matrix to $\bm\zeta$. This is the matrix of the static HF
linear response (coupled-perturbed HF) problem,\cite{Saue2003} and the equations need to be solved once, whatever the number
of properties. The relaxed property is Eq.~\eqref{eq:master} with
$\gamma_{pq}[\bm\lambda']+\dg_{pq}$ replaced by $\gamma^0_{pq}+D_{pq}$, where the relaxed correlation density is
\begin{equation}
\begin{aligned}
D_{ij}&=\gamma^{\rm c}_{ij}+\zeta_{ij}, & D_{ab}&=\gamma^{\rm c}_{ab}+\zeta_{ab},\\
D_{ai}&=\gamma^{\rm c}_{ai}+\bar\kappa_{ai}, & D_{ia}&=\gamma^{\rm c}_{ia}+\bar\kappa^*_{ai},
\end{aligned}
\label{eq:Dblocks}
\end{equation}
so that relaxed and unrelaxed properties differ only through the density.

Two contributions are not included. (i) With a frozen core or deleted virtuals, the rotations between correlated and
uncorrelated spinors are no longer redundant and are missing from Eq.~\eqref{eq:Z};\cite{Lee1991,Hald2003,vanStralen2005,Liu2021}
they are contained in the core increment $\Delta_{\rm core}$, computed with all occupied spinors correlated. (ii) The
rotations between occupied electronic and negative-energy spinors\cite{Saue2003} were included in the relaxed
four-component MP2 density of van Stralen and co-workers\cite{vanStralen2005} and in the spin-free Dirac--Coulomb CC
gradients of Cheng and Gauss,\cite{Cheng2011} and formulated but not implemented by Shee and co-workers;\cite{Shee2016}
with X2Cmmf they do not arise as such.
For magnetic properties they are not small, since the diamagnetic contribution is carried by the electron--positron rotations.\cite{Aucar1999,Saue2003,Shee2016,Ilias2007}

\subsection{Parity violation}\label{sec:theory_pv}
The dominant parity-violating electron--nucleus interaction is the nuclear-spin-independent coupling of the axial-vector
electron current to the vector nucleon current, an effective contact interaction mediated by $Z^0$ exchange; the
nuclear-spin-dependent terms do not contribute to $\Epv$ of a closed-shell molecule.\cite{Laerdahl1999,Berger2019} The
operator is\cite{Hegstrom1980,Laerdahl1999,Berger2019}
\begin{equation}
\begin{gathered}
\Hpv=\frac{G_F}{2\sqrt2}\sum_A Q_{W,A}\sum_i\gamma^5_i\,\rho_A(\bm r_i),\\
Q_{W,A}=-N_A+Z_A\big(1-4\sin^2\theta_W\big),
\end{gathered}
\label{eq:HPV}
\end{equation}
with $G_F=2.22254\times10^{-14}$~E$_h a_0^3$ the Fermi constant ($G_F/(\hbar c)^3=1.16639\times10^{-5}$~GeV$^{-2}$ of
Ref.~\citenum{PDG1994}, converted to E$_h a_0^3$ with the CODATA 2022 constants\cite{CODATA2022}), $\rho_A$ the normalized (Gaussian\cite{Visscher1997NUC})
nuclear charge density, and $Q_{W,A}$ the weak nuclear charge, which depends on the neutron number $N_A$, the proton
number $Z_A$ and the weak mixing angle $\theta_W$.\cite{Sunaga2021} The
chirality operator $\gamma^5$ couples the large and small components, and
$\langle\gamma^5\rho_A\rangle=\int\rho_A(\bm r)\,\gamma^5(\bm r)\,d\bm r$, with the electron chirality density
evaluated in the basis as\cite{Bast2011}
\begin{equation}
\gamma^5(\bm r)=\sum_{\kappa\lambda}\Big[\chi_\kappa^\dagger(\bm r)\chi_\lambda(\bm r)D_{\lambda\kappa}
+\chi_\lambda^\dagger(\bm r)\chi_\kappa(\bm r)D_{\kappa\lambda}\Big],
\label{eq:g5}
\end{equation}
where $\kappa$ and $\lambda$ run over large- and small-component basis functions $\chi$ and $D$ is the density matrix in
this basis.
With the Dirac--Coulomb and X2Cmmf Hamiltonians the spin--orbit coupling that $\Epv$ requires in a closed-shell
molecule\cite{Hegstrom1980,Bast2011} is contained in the HF spinors, and $\Epv$ is the first-order property of
Section~\ref{sec:theory_unr} with $\hat H_X=\Hpv$,
\begin{equation}
\begin{gathered}
\Epv=\sum_A\frac{G_F}{2\sqrt2}\,Q_{W,A}\,M_{\mathrm{PV}}^A,\\
M_{\mathrm{PV}}^A=\langle\gamma^5\rho_A\rangle=\sum_{pq}D_{pq}\,\langle\varphi_p|\gamma^5\rho_A|\varphi_q\rangle ,
\end{gathered}
\label{eq:EPVD}
\end{equation}
where $D$ is the HF density plus the unrelaxed (Eq.~\eqref{eq:master}) or relaxed (Eq.~\eqref{eq:Dblocks})
correlation density, back-transformed to the basis functions; with X2Cmmf the operator is picture-change transformed (Section~\ref{sec:theory_ham}). The
splitting between the enantiomers is $\Delta\Epv=2\Epv$; we report $\Epv$ or $M_{\mathrm{PV}}=\sum_XM_{\mathrm{PV}}^X$, summed over the two heavy nuclei X.

\section{Implementation}\label{sec:impl}
The RELCCSD module of DIRAC provides two- and four-component CCSD and CCSD(T) energies in the binary double groups.\cite{Visscher1995,Visscher1996,Visscher1996CPL,Pernpointner2003}
Shee and co-workers added the $\Lambda$ equations and the unrelaxed CCSD one-particle density, from which any one-electron
property available in DIRAC can be evaluated.\cite{Shee2016} In the present work we extend this module in two directions:
the (T) contributions to the $\Lambda$ equations and to the density, and the orbital response. Algorithm~\ref{alg:relcc}
summarizes a relaxed CCSD(T) property calculation.

\begin{algorithm*}
\caption{CCSD(T) one-electron properties in RELCCSD, unrelaxed and orbital-relaxed.}
\label{alg:relcc}
\small
\KwIn{HF spinors and orbital energies; property operators $\hat H_X$}
\KwOut{$\langle\hat H_X\rangle$ at the unrelaxed and relaxed CCSD(T) level}
transform the integrals to the spinor basis\;
solve the CCSD equations for $T_1$, $T_2$\;
\ForEach{symmetry-distinct occupied triple $i>j>k$\label{alg:tloop}}{
  form the (T) intermediates and accumulate $E_{(T)}$\;
  accumulate the $\Lambda$ source terms, Eqs.~\eqref{eq:Xa} and \eqref{eq:Xab}\;
  accumulate $\dg_{ii}$, $\dg_{aa}$, Eq.~\eqref{eq:dgdiag}, and $\dg_{ai}$, Eq.~\eqref{eq:dgai}\;
  accumulate the triples two-particle density, Eq.~\eqref{eq:GT}\;
}
solve the $\Lambda$ equations with the (T) source terms\;
form $D=\gamma+\dg$ with $\dg_{ii}$, $\dg_{aa}$ and $\dg_{ai}$\;
\ForEach{block of $\Gamma$, Eqs.~\eqref{eq:G44}--\eqref{eq:Govvv}\label{alg:gblocks}}{
  contract with the integral block in memory into $I$, Eqs.~\eqref{eq:Ixi} and \eqref{eq:Ixa}; discard the block\;
}
form the orbital gradient, Eq.~\eqref{eq:grad}\;
$\zeta_{ij}$, $\zeta_{ab}\leftarrow$ closed form, Eq.~\eqref{eq:zoo}\;
$D_{ij}\leftarrow D_{ij}+\zeta_{ij}$, $D_{ab}\leftarrow D_{ab}+\zeta_{ab}$; store $D$, the unrelaxed density of Eq.~\eqref{eq:master}\label{alg:unrinv}\;
\If{relaxed}{
  solve the Z-vector equations~\eqref{eq:Z} for $\bar\kappa_{ai}$\label{alg:zvec}\;
  $D\leftarrow$ relaxed density, Eq.~\eqref{eq:Dblocks}; store $D$\;
}
back-transform the stored densities to the atomic-orbital basis\;
\ForEach{$\hat H_X$}{$\langle\hat H_X\rangle\leftarrow\mathrm{Tr}(D\,h_X)$\;}
\end{algorithm*}

The triples loop (line~\ref{alg:tloop}) adds matrix multiplications of the same type as those of the (T) energy, so the
property terms scale as $o^3v^4$, like the energy. The
elements $\dg_{ij}$ with $i\neq j$ couple the amplitudes of two occupied triples, $(ikl)$ and $(jkl)$, whereas the loop
holds one at a time; they are therefore obtained from the orbital gradient, as $\dg_{ij}=\zeta_{ij}$, and likewise
$\dg_{ab}=\zeta_{ab}$ for $a\neq b$ (line~\ref{alg:unrinv}; supplementary material, Section~S1.1). An unrelaxed CCSD(T) calculation thus requires
the orbital gradient but no Z-vector equations, and a relaxed one gives the unrelaxed properties as well. The
non-separable two-particle density is never stored as a whole: only its (T) part, Eq.~\eqref{eq:GT}, is kept from the triples
loop, and the six symmetry-distinct blocks are formed one at a time (line~\ref{alg:gblocks}) and contracted with the integral blocks that RELCCSD already holds; the $vvvv$ block requires
a single pass over the $\langle vv\|vv\rangle$ integrals. The Z-vector
equations (line~\ref{alg:zvec}) are solved with the static linear-response solver that RELCCSD uses for relaxed MP2
densities.\cite{vanStralen2005} Both densities are stored on file, so the final contraction is that of
Ref.~\citenum{Shee2016} and all property operators of DIRAC can be used without further changes. As in the
equation-of-motion CC implementation of Shee and co-workers,\cite{Shee2018} the two-particle density, the
generalized Fock matrix and the orbital gradient are written with the tensor-contraction routines of
Ref.~\citenum{Shee2016}, which handle the permutational and double-group symmetry of the
stored tensors and the algebra of the point group, and with the integral sorting, symmetry blocking and MPI
distribution of the original RELCCSD code;\cite{Visscher1995,Visscher1996,Pernpointner2003} the (T) terms are evaluated
in the triples loop of Ref.~\citenum{Visscher1996} with its blocking. This infrastructure was used without structural
changes.

\section{Computational details}\label{sec:comp}
We used a development version of DIRAC.\cite{DIRAC2020} The four sets of calculations are summarized in Table~\ref{tab:setup}.

\begin{table*}
\begin{threeparttable}
\caption{Computational set-ups.}
\label{tab:setup}
\small\setlength{\tabcolsep}{6.5pt}
\begin{tabular}{@{}lllll@{}}
\toprule
calculations & used in & Hamiltonian & basis & correlated spinors\\
\midrule
\ce{H2O2}, \ce{H2S2}, as in Ref.~\citenum{Thyssen2000} & Table~\ref{tab:pvh2o2}, Figure~\ref{fig:torsion} & Dirac--Coulomb\tnote{a} & cc-pVDZ based\tnote{b} & all\\
\ce{H2X2} series & Tables~\ref{tab:h2x2}--\ref{tab:budget} & X2Cmmf, QED for Se, Te, Po & dyall.aae3z + tight\tnote{c} & production window\tnote{d}\\
core increment $\Delta_{\rm core}$ & Tables~\ref{tab:h2x2}--\ref{tab:budget} & X2Cmmf & dyall.ae2z\tnote{e} & all occupied\tnote{e}\\
Gaunt correction & Table~\ref{tab:budget} & Dirac--Coulomb--Gaunt, HF & dyall.aae3z + tight\tnote{c} & ---\\
\bottomrule
\end{tabular}
\begin{tablenotes}\footnotesize
\item[a] (SS$|$SS) integrals neglected, as in Ref.~\citenum{Thyssen2000}, with the interatomic energy correction of
Ref.~\citenum{Visscher1997LV}; included in all other set-ups.
\item[b] Uncontracted; H: cc-pVDZ, O: cc-pVDZ+3p,\cite{Dunning1989} S: cc-pVDZ+2p,\cite{Woon1993} labelled +3p in Table~IV of
Ref.~\citenum{Thyssen2000}; only +2p reproduces its HF value.\cite{Shee2016}
\item[c] With the tight functions of Ref.~\citenum{Sunaga2021}.
\item[d] Table~\ref{tab:h2x2geo}.
\item[e] No tight functions; virtuals below 1000~E$_h$.
\end{tablenotes}
\end{threeparttable}
\end{table*}

\paragraph{Hamiltonians, basis sets and structures.} The \ce{H2X2} series used the X2Cmmf Hamiltonian\cite{Sikkema2009}
built from four-component HF with the (SS$|$SS) integrals, as in Ref.~\citenum{Sunaga2021}, with the Uehling and
Flambaum--Ginges potentials\cite{Uehling1935,Flambaum2005,Sunaga2022} for Se, Te and Po; the comparison with
Thyssen and co-workers\cite{Thyssen2000} used the Dirac--Coulomb Hamiltonian. The Gaunt interaction was evaluated at
the HF level, for the error budget only. Nuclei were Gaussian charge distributions,\cite{Visscher1997NUC} except in the dipole tests and in the comparison with
DALTON, which used point nuclei (supplementary material, Section~S8). The series used
the dyall.aae3z basis sets\cite{Dyall2002,Dyall2006,Dyall2012,Dyall2016} with the tight functions optimized by Sunaga
and Saue for the PV operator\cite{Sunaga2021} and the structures of Ref.~\citenum{Laerdahl1999}
(Table~\ref{tab:h2x2geo}); core increments used dyall.ae2z without tight functions, which at the double-zeta level
are available only for Se.\cite{Sunaga2021} \ce{H2O2} and \ce{H2S2} were computed in the basis sets of
Ref.~\citenum{Thyssen2000} at the same structures; validation tests used smaller basis sets (supplementary material). The dihedral angle
$\phi$ (H--X--X--H) follows the IUPAC convention, in which $0<\phi<180^\circ$ is the P enantiomer, and all values refer
to the P enantiomer at $\phi=+45^\circ$, the structure of Ref.~\citenum{Sunaga2021}. Since $Q_W<0$ for O to Po,
$\Epv$ and $M_{\mathrm{PV}}$ have opposite signs; the H nuclei, with $Q_W>0$,
contribute about $2\times10^{-5}$ of $\Epv$ or less at $\phi=45^\circ$. Both are odd in $\phi$: the \ce{H2O2} values of
Table~\ref{tab:pvh2o2} and the torsion scans of Figure~\ref{fig:torsion} were computed for the mirror image and are
reported with reversed sign (supplementary material, Section~S8).

\begin{table*}
\begin{threeparttable}
\caption{\ce{H2X2} series: structures,\cite{Laerdahl1999} tight functions\cite{Sunaga2021} and correlation windows.}
\label{tab:h2x2geo}
\small
\begin{tabular}{lrrrlrr}
\toprule
X & $r_{\mathrm{XX}}$ (\AA) & $r_{\mathrm{XH}}$ (\AA) & $\angle\mathrm{XXH}$ & tight & occupied above (E$_h$) & virtuals below (E$_h$)\\
\midrule
O  & 1.490 & 0.970 & $100^\circ$ & 2p   & $-30$   & 100\\
S  & 2.055 & 1.352 & $92^\circ$  & 1s3p & $-30$   & 100\\
Se & 2.480 & 1.450 & $92^\circ$  & 2p   & $-31$   & 100\\
Te & 2.840 & 1.640 & $92^\circ$  & 1p   & $-10$   & 105\\
Po & 2.910 & 1.740 & $92^\circ$  & ---  & $-7.38$ & 100\\
\bottomrule
\end{tabular}
\end{threeparttable}
\end{table*}

\paragraph{Correlation treatment.} All coupled-cluster calculations used the RELCCSD
module of DIRAC,\cite{Visscher1995,Visscher1996,Pernpointner2003,Shee2016} extended as described in
Section~\ref{sec:impl}. Amplitudes were converged to a root-mean-square change of $10^{-12}$ between
iterations, multipliers to the same threshold or for at most 30 iterations, the default limit; for \ce{H2O2} the change
is then $1.5\times10^{-12}$ and full convergence alters $M_{\mathrm{PV}}$ by less than $10^{-6}$ (relative). In the set-up of Ref.~\citenum{Thyssen2000} all electrons of \ce{H2O2} and \ce{H2S2} were correlated; the series used the
correlation windows of Sunaga and Saue\cite{Sunaga2021} (Table~\ref{tab:h2x2geo}). For Po the window falls inside the
4f shell (4f$_{5/2}$ at $-7.49$~E$_h$ frozen, 4f$_{7/2}$ at $-7.27$~E$_h$ correlated); correlating 4f$_{5/2}$ changes
$\Epv$ by $+0.33\%$ (unrelaxed CCSD, dyall.ae2z), a contribution contained in $\Delta_{\rm core}$. All production and torsion
calculations are in the $C_2$ double group, in complex arithmetic; the validation tests cover real and complex arithmetic
(supplementary material, Section~S4).

\paragraph{Core increment.} Frozen shells and deleted virtuals are accounted for by the relative core increment
\begin{equation*}
\Delta_{\rm core}=\frac{\Epv(\text{ae2z, all occupied})}{\Epv(\text{ae2z, production window})}-1,
\end{equation*}
evaluated at the relaxed CCSD(T) level in dyall.ae2z without tight functions, with all occupied spinors and the
virtuals below 1000~E$_h$ correlated, and applied to the dyall.aae3z values, $\Epv\to(1+\Delta_{\rm core})\,\Epv$. Since
the core rotations are part of the Z-vector equations of the all-occupied calculation, $\Delta_{\rm core}$ contains both
the core correlation and the core response missing from the production window, assuming that both transfer from
dyall.ae2z to dyall.aae3z. The 1000~E$_h$ cutoff is needed because the virtuals that correlate the $n-2$ shell lie
largely above 100~E$_h$: for Se, correlating 1s2s2p raises $|\Epv|$ above its value in the production window by
1.15\% when the virtuals remain cut at 100~E$_h$, but by only 0.19\% when all virtuals are included (relaxed CCSD(T); supplementary material, Section~S5). For O, where all electrons are correlated,
$\Delta_{\rm core}$ is the effect of the 100~E$_h$ virtual cutoff.

\paragraph{SCF convergence.} The HF calculations of the series used the default SCF convergence of DIRAC, as in
Ref.~\citenum{Sunaga2021} (gradient norm 6--$9\times10^{-8}$~E$_h$). Since $\Epv$ depends to first order on the
residual orbital error, we tested this for \ce{H2O2}: converging the SCF to the noise floor of the Fock matrix (gradient
norm $1.5\times10^{-8}$~E$_h$) reduces $|\Epv|$ by 0.23--0.25\% at all levels, leaves the triples and relaxation
corrections unchanged to 0.01 percentage points, and brings the relative difference between the X2Cmmf and
four-component HF values from $1.5\times10^{-3}$ to about $10^{-5}$ or less. The \ce{H2O2} values of
Tables~\ref{tab:h2x2}--\ref{tab:budget} therefore use the converged SCF, except for the ratios $\Delta_{\rm core}$ and
Gaunt in Table~\ref{tab:budget}, taken from default-SCF calculations; for S, where the relative error is about
$10^{-4}$, and for Se, Te and Po, where it is below $3\times10^{-5}$ (supplementary material, Section~S3.2), the default was
kept. The analytic values in the set-up of Ref.~\citenum{Thyssen2000} (Table~\ref{tab:pvh2o2},
Figure~\ref{fig:torsion}) used a gradient norm of at most $10^{-9}$~E$_h$.

\paragraph{Finite-field references.} Finite-field (FF) derivatives were obtained from central differences,
\begin{equation}
D(h)=\frac{E(h)-E(-h)}{2h},
\label{eq:cdiff}
\end{equation}
with Richardson extrapolation,
\begin{equation}
D_{\mathrm R}(h)=\frac{4D(h)-D(2h)}{3},
\label{eq:richardson}
\end{equation}
where $h=10^{-3}$~E$_h a_0^3$ for \ce{H2O2} and $2.5\times10^{-4}$~E$_h a_0^3$ for \ce{H2S2} (other steps: supplementary material, Section~S3). For relaxed derivatives the operator was added in the SCF, converged to a gradient norm of
4--$5\times10^{-10}$~E$_h$ (below $4\times10^{-9}$ in the supplementary material), with the Fock-matrix screening tightened to $10^{-16}$. For unrelaxed derivatives it was
added to the Fock operator of the correlated step, with all electrons correlated, for CCSD only, because the (T)
energy of RELCCSD requires a canonical Fock matrix. The relative precision
is about $10^{-5}$ for O (MP2: $10^{-4}$) and $2\times10^{-5}$ for S (supplementary material, Section~S3.1). In the
non-relativistic limit the properties were compared with those of DALTON.\cite{Aidas2014,Hald2003}

\paragraph{PV constants.} We used $\sin^2\theta_W=0.2319$, as in Ref.~\citenum{Sunaga2021}, and the neutron numbers
of \ce{^{1}H}, \ce{^{16}O}, \ce{^{32}S}, \ce{^{80}Se}, \ce{^{130}Te} and \ce{^{209}Po}, as in
Ref.~\citenum{Laerdahl1999}. Since $\Epv$ is linear in $Q_{W,A}$, values for another $\sin^2\theta_W$ follow by
rescaling.

\section{Results and discussion}\label{sec:results}
\subsection{Validation}\label{sec:valrel}
No independent analytic CCSD(T) code exists for the Dirac--Coulomb and X2Cmmf Hamiltonians, so the densities
were validated against FF derivatives with the same program, Hamiltonian and correlation space and, in the
non-relativistic limit, against DALTON (supplementary material, Section~S4). In the non-relativistic limit the unrelaxed and
relaxed CCSD and CCSD(T) dipole moments in the 6-31G basis agree with DALTON to $10^{-8}$~$e a_0$, with all electrons
correlated and, for \ce{H2O}, with a frozen core, and in dyall.v2z the dipole and quadrupole moments, electric field gradients (EFGs) and densities
at the nuclei agree to $5\times10^{-10}$ or better (relative deviation for values above 1; supplementary material, Tables~S4 and S6). For the Dirac--Coulomb Hamiltonian, with and without spin--orbit coupling, we compared
unrelaxed CCSD dipole moments and relaxed CCSD(T) EFGs with FF derivatives; the largest deviation is $1.3\times10^{-8}$~a.u.
(supplementary material, Tables~S5 and S7). The EFG is the more relevant test for $\Hpv$, since both depend on
the density near the nuclei.

\subsection{\ce{H2O2} and \ce{H2S2}: triples, relaxation and the finite-field values of Thyssen and co-workers}\label{sec:pvh2o2}
Table~\ref{tab:pvh2o2} compares analytic and FF values for \ce{H2O2} and \ce{H2S2} in the set-up of Thyssen
and co-workers.\cite{Thyssen2000} Within the FF precision, about $10^{-5}$ for O and $2\times10^{-5}$ for S
(Section~\ref{sec:comp}), analytic and FF values agree at every relaxed level and, for \ce{H2O2}, also for unrelaxed CCSD
(to $7\times10^{-6}$). These are the first analytic relaxed CC values of $\Epv$.

\begin{table*}
\begin{threeparttable}
\caption{$\langle\gamma^5\rho_A\rangle$ ($10^{-5}$~$a_0^{-3}$, sum over both heavy nuclei) of \ce{H2O2} and \ce{H2S2},
Dirac--Coulomb, all electrons correlated, P enantiomer, $\phi=45^\circ$. $10^{-5}$~$a_0^{-3}$ corresponds to
$\Epv=-5.8312\times10^{-19}$~E$_h$ (O) and $-1.16623\times10^{-18}$~E$_h$ (S).}
\label{tab:pvh2o2}
\small\setlength{\tabcolsep}{4pt}
\begin{tabular}{llrrrr}
\toprule
 & & unrelaxed & \multicolumn{2}{c}{relaxed} & \\
 & & analytic & analytic & FF & Ref.~\citenum{Thyssen2000}\tnote{a}\\
\midrule
\ce{H2O2} & HF       & $1.160423$ & $1.160423$ & $1.160413$ & $1.1602$\\
          & MP2       & ---        & ---        & $0.993668$ & $0.9926$\\
          & CCSD      & $1.049698$ & $1.060745$ & $1.060747$ & $1.0598$\\
          & CCSD(T)   & $1.048384$ & $1.049941$ & $1.049941$ & $1.0490$\\
          & (T) (\%)  & $-0.13$ & $-1.02$ & $-1.02$ & $-1.0$\\
\ce{H2S2} & HF       & $17.83222$ & $17.83222$ & $17.83247$ & $17.832$\\
          & MP2       & ---        & ---        & $18.18197$ & $18.166$\\
          & CCSD      & $17.96915$ & $17.91238$ & $17.91260$ & $18.566$\\
          & CCSD(T)   & $17.97950$ & $18.01651$ & $18.01668$ & $18.122$\\
          & (T) (\%)  & $+0.06$ & $+0.58$ & $+0.58$ & $-2.39$\\
\bottomrule
\end{tabular}
\begin{tablenotes}\footnotesize
\item[a] Values per nucleus multiplied by two; HF analytic, correlated values from a relaxed FF central difference
at $h=10^{-3}$.
\item[] MP2: relaxed FF only. Our FF values: Richardson extrapolation (Section~\ref{sec:comp}).
\end{tablenotes}
\end{threeparttable}
\end{table*}

Here and below the triples correction is CCSD(T) minus CCSD at the same level of relaxation, relative to CCSD.
For \ce{H2O2} the relaxation of CCSD, $+1.05\%$, is as large as the relaxed triples correction, $-1.02\%$. The
unrelaxed triples correction has the sign of the relaxed one but is several times smaller, $-0.13\%$ against
$-1.02\%$ for \ce{H2O2} and $+0.06\%$ against $+0.58\%$ for \ce{H2S2}: the relaxation of the (T) contribution is comparable in size to
that of CCSD and of opposite sign, so that CCSD(T) as a whole changes by only about 0.2\% on relaxation. Relaxation is
small compared with $\Epv$, as Shee and co-workers concluded for \ce{H2O2},\cite{Shee2016} but not compared with the
correlation effects beyond CCSD, so unrelaxed and relaxed values must not be mixed. For \ce{H2O2} the relaxed CCSD(T)
value reproduces that of Thyssen and co-workers to 0.1\%, including their triples correction.

For \ce{H2S2} our HF and MP2 values agree with those of Thyssen and co-workers, but their CCSD and CCSD(T) values are
3.6\% and 0.6\% larger than ours, and their triples correction, obtained as the difference from their CCSD value, has the
opposite sign. Relaxation, to which Shee and
co-workers ascribed the difference,\cite{Shee2016} changes CCSD by only $-0.3\%$, away from Ref.~\citenum{Thyssen2000}.
Neither the convergence of the CC equations, the FF protocol, the virtual space, nor a Fock matrix of the correlated
step that omits the field, which would also change MP2 strongly, explains it (supplementary material, Section~S4.3). The
origin of this difference remains open.

\begin{figure*}
\centering
\includegraphics[width=\textwidth]{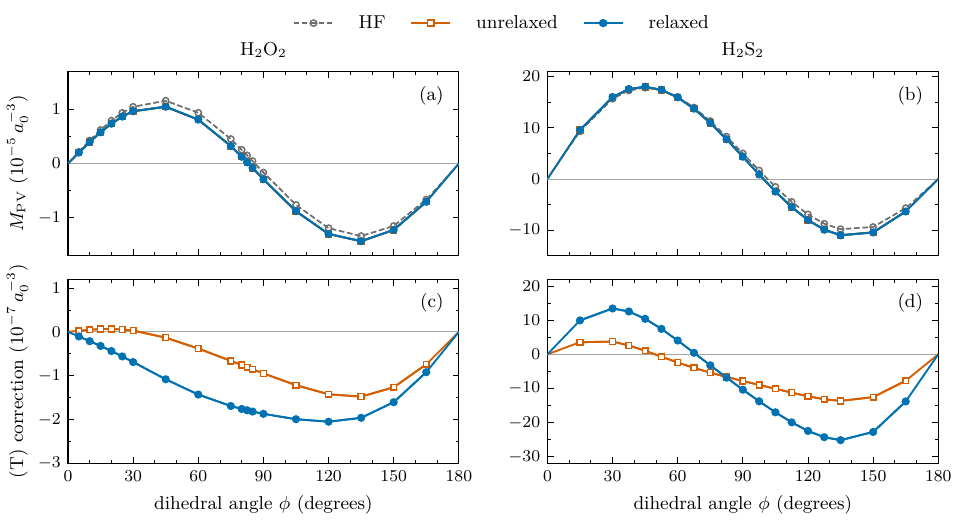}
\caption{Torsional dependence of $M_{\mathrm{PV}}$ of \ce{H2O2} (left, cc-pVDZ+3p) and
\ce{H2S2} (right, cc-pVDZ+2p), Dirac--Coulomb, all electrons correlated. (a, b) HF, unrelaxed CCSD(T) and relaxed CCSD(T).
(c, d) Triples correction, CCSD(T) minus CCSD, unrelaxed and relaxed; the difference is the orbital response to the
(T) density. $\phi$
as in Section~\ref{sec:comp}, P enantiomer; the scans were computed for the mirror image and are shown with reversed
sign, so that the values at $45^\circ$ are those of Table~\ref{tab:pvh2o2}. At $0^\circ$ and $180^\circ$ the molecules
are planar and all values vanish by symmetry; symbols mark the computed points.}
\label{fig:torsion}
\end{figure*}

Along the torsion (Figure~\ref{fig:torsion}; supplementary material, Tables~S8 and S9) correlation moves the
sign change of $\Epv$ from $86^\circ$ to $83^\circ$ for \ce{H2O2}, as found by Horn\'y and Quack (from about $87^\circ$
to $82^\circ$),\cite{Horny2015} and from $101.4^\circ$ to $99.5^\circ$ for \ce{H2S2}; relaxation moves it by at most
$0.3^\circ$. The CCSD correlation contribution follows the unrelaxed CCSD curves of Shee and co-workers,\cite{Shee2016}
for \ce{H2S2} only qualitatively because they used a different basis set (cc-pCVTZ).
Away from the nodes relaxation changes CCSD(T) by only 0.1--0.3\%. Both triples corrections vary smoothly with the
angle, but their difference, the orbital response to the (T) density, is not small, up to 1.7\% of CCSD more than $10^\circ$
from the nodes (\ce{H2S2}, $112.5^\circ$), enough to reverse the sign of the triples correction of \ce{H2O2} below about $33^\circ$ and of \ce{H2S2}
between about $49^\circ$ and $68^\circ$. Unrelaxed triples corrections therefore
do not replace relaxed ones for $\Epv$.

\subsection{The \ce{H2X2} series}\label{sec:h2x2}
Table~\ref{tab:h2x2} collects our values. HF energies and $\Epv$ agree with the outputs of Sunaga and
Saue\cite{Sunaga2021} (supplementary material, Table~S13).

\begin{table*}
\begin{threeparttable}
\caption{$\Epv$ of \ce{H2X2} in units of $10^{n}$~E$_h$ (exponent $n$ in the second column), X2Cmmf, dyall.aae3z with
tight functions, production windows; QED: Uehling and Flambaum--Ginges potentials. HF is variational, so its value is the same with and without orbital relaxation.
HF and unrelaxed CCSD values with and without QED are given in the supplementary material (Table~S15).}
\label{tab:h2x2}
\small\setlength{\tabcolsep}{3pt}
\begin{tabular}{lr|r|r|rrrr|r}
\toprule
 & & & unrelaxed & \multicolumn{4}{c|}{relaxed} & Ref.~\citenum{Sunaga2021}\\
 & & & & & \multicolumn{3}{c|}{CCSD(T)} & \\
X & $n$ & HF & CCSD & CCSD & no QED & +QED & +$\Delta_{\rm core}$ & CCSD\\
\midrule
O\tnote{a}  & $-19$ & $-6.79196$ & $-5.90260$ & $-5.97492$ & $-5.85188$ & ---\tnote{b} & $-5.85532$\tnote{c} & $-5.91733$\\
S  & $-17$ & $-2.16023$ & $-2.16643$ & $-2.16006$ & $-2.14933$ & ---\tnote{b} & $-2.15173$\tnote{d} & $-2.16645$\\
Se & $-15$ & $-2.30104$ & $-2.28448$ & $-2.27972$ & $-2.24768$ & $-2.22201$ & $-2.22569$ & $-2.46267$\\
Te & $-14$ & $-3.40296$ & $-3.37674$ & $-3.35525$ & $-3.31161$ & $-3.25086$ & $-3.29926$ & $-3.53635$\\
Po & $-12$ & $-1.46718$ & $-1.31335$ & $-1.31297$ & $-1.28246$ & $-1.25263$ & $-1.26016$ & $-1.33734$\\
\bottomrule
\end{tabular}
\begin{tablenotes}\footnotesize
\item[a] Converged SCF; with the default SCF all values are 0.23--0.25\% larger (Section~\ref{sec:comp}).
\item[b] Not computed.
\item[c] All electrons correlated; $\Delta_{\rm core}$ is the effect of the 100~E$_h$ virtual cutoff.
\item[d] $\Delta_{\rm core}$ applied to the value without QED.
\end{tablenotes}
\end{threeparttable}
\end{table*}

For \ce{H2O2} and \ce{H2S2} our unrelaxed CCSD values also agree with those of Sunaga and Saue, to within $10^{-5}$ in
relative terms (for \ce{H2O2} with the same default SCF; supplementary material, Table~S13). For Se, Te and Po the CCSD values
disagree: Sunaga and Saue find $|\Epv|$ 7.0\% (Se) and 3.9\% (Te) above HF, we find
it slightly below, although the correlation energies agree to 0.01\% (Se), 0.03\% (Te) and 0.2\% (Po).
\label{sec:exacorr}
The likely cause is the reference Fock matrix of the correlated step. These CCSD values of Ref.~\citenum{Sunaga2021} were
computed with the ExaCorr module,\cite{Pototschnig2021} which in those runs rebuilt the Fock matrix from the transformed one-electron
integrals instead of taking the HF orbital energies; with X2Cmmf this matrix differs from the HF one, and its spurious
occupied--virtual elements change $\Epv$ at first order but the energy only at second order. With the HF orbital
energies ExaCorr and RELCCSD agree, and the rebuilt Fock matrix reproduces the effect on \ce{H2S2} (supplementary material,
Section~S6). The pattern of the values points to the same cause: the CCSD values of O and S, computed with
RELCCSD, agree with ours, whereas those of Se, Te and Po, computed with ExaCorr, do not, and only their outputs state
that the one-electron integrals of the preceding transformation were added to the Fock matrix.

With consistent references the relaxed triples correction is $-2.1\%$ for O and $-0.5\%$ for S, and
$-1.4\%$, $-1.3\%$ and $-2.3\%$ for Se, Te and Po. For the series we give only relaxed CCSD(T) values: the unrelaxed triples correction
differs from the relaxed one by the orbital response to the (T) density, which for \ce{H2O2} and \ce{H2S2} is as large as
the correction itself (Section~\ref{sec:pvh2o2}). For \ce{H2Po2} CCSD alone reduces $|\Epv|$ by 10.5\%, close to
\ce{H2O2}, although the $T_1$ diagnostic\cite{Lee1989} (0.012) gives no sign of multireference character. The
relaxation of CCSD is at most 1.2\% (O) and, for Se, Te and Po, changes by at most 0.23 percentage points between dyall.ae2z and
dyall.aae3z (supplementary material, Table~S16). QED (Uehling and Flambaum--Ginges potentials) reduces $|\Epv|$ by 1.1\% (Se), 1.8\% (Te) and 2.3\% (Po) and is
additive to correlation and relaxation to 0.1 percentage points.

At the relaxed CCSD(T) level correlation reduces $|\Epv|$ for every member, by 0.5--2.7\% from S to Te and by 13.8\% (O)
and 12.6\% (Po). For Se, Te and Po our relaxed CCSD(T) values (without QED) lie 4--9\% below the CCSD values of Ref.~\citenum{Sunaga2021}, for Se and Te
largely because of the reference Fock matrix (7.2 and 4.5 percentage points). The hierarchy of the corrections changes along the series: for \ce{H2Te2} QED is
larger than the CCSD correlation contribution and the relaxed triples and the core increment ($+1.5\%$, from the
shells up to 3d frozen in the production window) are about as large, whereas for \ce{H2Po2} CCSD dominates. A prediction of $\Epv$ for
heavy elements accurate to one per cent therefore requires the triples, QED and, where deep shells are frozen, the core
increment, and for the triples a basis beyond triple-zeta: the present values are uncertain by 1.2--1.8\%
(Section~\ref{sec:budget}).

\subsection{Density functionals revisited}\label{sec:dft}
Sunaga and Saue used their CCSD values to assess six density functionals, LDA (SVWN5),\cite{Slater1951,Vosko1980} BLYP,\cite{Becke1988,Lee1988,Miehlich1989} PBE,\cite{Perdew1996} B3LYP,\cite{Stephens1994,Becke1993,Hertwig1997} PBE0\cite{Adamo1999,Ernzerhof1999} and CAM-B3LYP,\cite{Yanai2004} for
$\Epv$ of the \ce{H2X2} series, in the same Hamiltonian and basis (Table~II of Ref.~\citenum{Sunaga2021}). Since the CCSD
references for Se, Te and Po are affected by the reference Fock matrix, we repeated the comparison with the DFT values of
their outputs and our CCSD(T) values, Table~\ref{tab:dft}. The CAM-B3LYP of Ref.~\citenum{Sunaga2021} is the standard functional;\cite{Yanai2004} CAM-B3LYP*, used in
the recent experimental proposals,\cite{Eduardus2026pt,Eduardus2026} is not in this set.

\begin{table*}
\begin{threeparttable}
\caption{Deviation (\%) of the DFT values of $\Epv$ of Ref.~\citenum{Sunaga2021} from its CCSD references and from
our relaxed CCSD(T) values with $\Delta_{\rm core}$ (no QED). MAD: mean absolute deviation.}
\label{tab:dft}
\small\setlength{\tabcolsep}{4pt}
\begin{tabular}{lrrrrrr}
\toprule
functional & O & S & Se & Te & Po & MAD\\
\midrule
\multicolumn{7}{l}{\emph{reference: CCSD of Ref.~\citenum{Sunaga2021}}}\\
PBE0      & $+9.6$  & $+11.0$ & $+4.4$  & $+5.4$  & $-1.8$  & 6.4\\
PBE       & $+5.9$  & $+15.3$ & $+7.7$  & $+7.8$  & $-5.7$  & 8.5\\
B3LYP     & $+10.1$ & $+18.9$ & $+13.5$ & $+14.0$ & $+2.6$  & 11.8\\
BLYP      & $+6.5$  & $+22.9$ & $+16.3$ & $+15.8$ & $-1.0$  & 12.5\\
LDA       & $+11.2$ & $+22.7$ & $+18.2$ & $+17.7$ & $-2.2$  & 14.4\\
CAM-B3LYP & $+12.0$ & $+21.0$ & $+19.4$ & $+20.5$ & $+13.3$ & 17.2\\
\midrule
\multicolumn{7}{l}{\emph{reference: relaxed CCSD(T) $+\Delta_{\rm core}$, this work}}\\
PBE0      & $+10.8$ & $+11.7$ & $+14.2$ & $+10.9$ & $+1.8$  & 9.9\\
PBE       & $+7.1$  & $+16.1$ & $+17.8$ & $+13.5$ & $-2.2$  & 11.3\\
B3LYP     & $+11.3$ & $+19.7$ & $+24.2$ & $+20.0$ & $+6.3$  & 16.3\\
BLYP      & $+7.7$  & $+23.8$ & $+27.2$ & $+21.8$ & $+2.6$  & 16.6\\
LDA       & $+12.4$ & $+23.6$ & $+29.3$ & $+23.9$ & $+1.4$  & 18.1\\
CAM-B3LYP & $+13.2$ & $+21.8$ & $+30.6$ & $+26.8$ & $+17.4$ & 22.0\\
\bottomrule
\end{tabular}
\end{threeparttable}
\end{table*}

The ranking of the functionals is unchanged: PBE0 is the best, followed by PBE, and from O to Te all functionals
overestimate $|\Epv|$. Since the errors have the same sign, the spread between functionals, used to judge the robustness
of DFT predictions of $\Epv$,\cite{Eduardus2026} underestimates the error. With consistent references the apparent
improvement of PBE0 from S (11\%) to Se and Te (4--5\%) disappears: its error is 11--14\% from S to Te, and that of the
other functionals larger, an order of magnitude above the uncertainty of the reference and several times the error of HF
itself (at most 2.2\%). For \ce{H2Po2} most functionals agree with CCSD(T) to a few per cent only because the large
correlation contribution ($-12.6\%$) brings the coupled-cluster value down to the DFT values. We use relaxed CCSD(T)
with the core increment as reference because the DFT values are relaxed all-electron expectation values; without the
core increment the deviations change by at most 1.9 percentage points.

\subsection{Sources of uncertainty}\label{sec:budget}
Table~\ref{tab:budget} collects the corrections computed here and the remaining sources of uncertainty as relative
changes of $|\Epv|$. For the heavier members triples, QED and, for Te and Po, the core increment are between 0.6\% and
2.3\%, the relaxation of CCSD is at most 0.64\%, and the corrections partly cancel. The Gaunt interaction and the SCF
estimates for S to Po are not added to the values of Table~\ref{tab:h2x2}; the core increment is applied to all
members, for O as the effect of the 100~E$_h$ virtual cutoff ($+0.06\%$).

From O to Se the largest term beyond the Dirac--Coulomb Hamiltonian is the Breit interaction; for Te the QED potentials
are as large, and for Po larger. Its Gaunt part, at the four-component HF level, reduces $|\Epv|$ by 11.0\% (O) to
1.5\% (Po) (supplementary material, Table~S17). For O and S this agrees with Berger's one-component estimate of the
spin--other-orbit term, 10.9\% and 4.5\%;\cite{Berger2008} for Se, Te and Po the four-component values are 1.3--2.0
times larger, since they also contain the higher-order relativistic effects and the remaining parts of the Gaunt
term. For \ce{H2O2} the Gaunt term is five times the relaxed triples correction and nine times the relaxation of CCSD,
so the next step towards an accurate value is the Breit term, not higher excitations. The Gaunt term is additive: for
\ce{H2Se2} (dyall.v2z) it is $-2.28\%$ at all levels, unrelaxed and relaxed, and changes the correlation, triples and
relaxation contributions by less than 0.01 percentage points (supplementary material, Table~S18); for \ce{H2O2} additivity
is assumed. Like Ref.~\citenum{Sunaga2021} and Section~\ref{sec:dft}, Table~\ref{tab:h2x2} refers to the
Dirac--Coulomb Hamiltonian; for comparison with experiment the Breit term must be added.

The largest uncertainty is the basis set of the triples correction, except for Te, where it is the core increment. Between dyall.ae2z and dyall.aae3z the relaxed (T)
correction changes by 1.0--1.4 percentage points for every member, always towards a larger reduction of $|\Epv|$; for O
the same trend appears between cc-pVDZ+3p ($-1.02\%$, Table~\ref{tab:pvh2o2}) and dyall.aae3z ($-2.06\%$). We take
the full difference as the uncertainty of (T); this should be conservative in size, but the residual error is likely to
reduce $|\Epv|$ further rather than be symmetric. For CCSD we use the calibration of Sunaga and Saue for \ce{H2Se2}:
in their calculations, with 1s2s2p frozen, dyall.aae3z differs from dyall.ae4z with all virtuals by 0.3\% when its
virtuals are cut at 100~E$_h$ and by 0.5\% without the cutoff (their Supplemental Material, Table~5), values that we use only as a difference between basis sets, since they were obtained with the
rebuilt Fock matrix of Section~\ref{sec:exacorr}.\cite{Sunaga2021} No such calibration is available for the other
molecules. To $\Delta_{\rm core}$, computed in dyall.ae2z, we assign its own size as uncertainty. The X2Cmmf Hamiltonian
neglects the picture change of the fluctuation potential (Section~\ref{sec:theory_ham}); with all spinors correlated
(dyall.v2z) it changes the relaxed CCSD(T) value relative to Dirac--Coulomb by $-0.45\%$ (O), $-0.07\%$ (S) and $-0.01\%$ (Se) (supplementary material,
Section~S5.2), and we take these values, with that of Se for Te and Po, as uncertainties. Combined as a
root sum of squares, the uncertainties amount to 1.2--1.8\% of the final values of Table~\ref{tab:h2x2}, with the Gaunt
interaction kept apart.

The SCF convergence error is removed for \ce{H2O2} (Section~\ref{sec:comp}); for S to Po we estimate it roughly, from
the difference between X2Cmmf and Dirac--Coulomb HF values, as 0.01\% for S and less for the heavier members. The DFT
values of Ref.~\citenum{Sunaga2021}, presumably also obtained with the default SCF, carry an error of the same order,
negligible against their deviations in Table~\ref{tab:dft}.

Excitations beyond (T) are estimated from the literature. For the effective electric field of ThO, a P,T-odd property
also governed by the mixing of valence $s$ and $p$ spinors at a heavy nucleus, CCSDT and CCSDTQ differ from CCSD(T) by
at most 0.1~GV/cm, against $-2.6$~GV/cm for (T), with 18 correlated electrons in a minimal basis and a
scalar-relativistic pseudopotential.\cite{Skripnikov2016} For the EFG of Li and Al nuclei, a less direct analogue, the
full quadruples correction is at most 4.7\% of the full triples correction (AlH) and below 0.4\% in the other
molecules.\cite{Fabbro2025} On this basis we assume that higher excitations amount to at most one quarter of the relaxed (T) correction, 0.5\%
for O and 0.3--0.6\% for Se, Te and Po, smaller than the basis-set uncertainty of (T); this is an assumption, not a
computed bound.

\begin{table*}
\begin{threeparttable}
\caption{Corrections and error sources for $\Epv$ of \ce{H2X2}: relative change of $|\Epv|$ (\%).}
\label{tab:budget}
\small\setlength{\tabcolsep}{4pt}
\begin{tabular}{lrrrrr}
\toprule
 & O & S & Se & Te & Po\\
\midrule
\multicolumn{6}{l}{\emph{computed in this work}}\\
(T), relaxed                            & $-2.06$ & $-0.50$ & $-1.41$ & $-1.30$ & $-2.32$\\
orbital relaxation, CCSD                 & $+1.23$ & $-0.29$ & $-0.21$ & $-0.64$ & $-0.03$\\
QED (Uehling + Flambaum--Ginges)        & --- & --- & $-1.14$ & $-1.83$ & $-2.33$\\
$\Delta_{\rm core}$\tnote{a}           & $+0.06$\tnote{b} & $+0.11$ & $+0.17$ & $+1.49$ & $+0.60$\\
Gaunt interaction, HF\tnote{c}         & $-11.0$ & $-4.7$ & $-2.3$ & $-1.8$ & $-1.5$\\
SCF convergence\tnote{d}                & applied & $-0.01$ & $<0.01$ & $<0.01$ & $<0.01$\\
\midrule
\multicolumn{6}{l}{\emph{uncertainties (estimates)}}\\
excitations beyond (T)\tnote{e}         & $0.5$ & $0.1$ & $0.35$ & $0.3$ & $0.6$\\
(T), basis set, aae3z vs.\ ae2z\tnote{f} & $1.0$ & $1.1$ & $1.0$ & $1.0$ & $1.4$\\
CCSD, basis set, aae3z vs.\ ae4z\tnote{g} & n.a.\tnote{h} & n.a. & $0.5$ & n.a. & n.a.\\
relaxation, CCSD, aae3z vs.\ ae2z\tnote{i} & n.a.\tnote{h} & n.a. & $0.1$ & $0.02$ & $0.2$\\
$\Delta_{\rm core}$, basis set\tnote{j} & $0.06$ & $0.1$ & $0.17$ & $1.5$ & $0.6$\\
X2Cmmf vs.\ Dirac--Coulomb\tnote{k}     & $0.45$ & $0.07$ & $0.01$ & $0.01$ & $0.01$\\
PV operator near the nucleus\tnote{l}   & $0.9$ & $0.5$ & $0.6$ & $0.1$ & $0.1$\\
combined (root sum of squares)\tnote{m} & $1.5$ & $1.2$ & $1.3$ & $1.8$ & $1.7$\\
\bottomrule
\end{tabular}
\begin{tablenotes}\footnotesize
\item[a] Relaxed CCSD(T), dyall.ae2z, all occupied spinors, virtuals below 1000~E$_h$ (supplementary material, Table~S12).
\item[b] All electrons of O correlated; effect of the 100~E$_h$ virtual cutoff.
\item[c] Four-component HF; not added to Table~\ref{tab:h2x2}. Spin--other-orbit estimate of Ref.~\citenum{Berger2008}:
$-10.9$, $-4.5$, $-1.8$, $-1.1$, $-0.7\%$. Default SCF (O: $\pm0.1$ percentage points).
\item[d] O: converged SCF used (default: $+0.23$ to $+0.25\%$). S to Po: rough estimates, not applied (supplementary material, Section~S3.2).
\item[e] Assumed: one quarter of the relaxed (T) correction.
\item[f] Relaxed (T) in dyall.ae2z: $-1.08$, $+0.57$, $-0.37$, $-0.27$, $-0.94\%$.
\item[g] \ce{H2Se2}, CCSD, Ref.~\citenum{Sunaga2021} (supplementary Table~5).
\item[h] Not available; not in the combined value.
\item[i] Change of the CCSD relaxation between the two basis sets (supplementary material, Table~S16); that of the relaxed (T)
correction is included in the basis-set uncertainty of (T).
\item[j] $|\Delta_{\rm core}|$.
\item[k] Relaxed CCSD(T), all spinors, dyall.v2z (supplementary material, Section~S5.2); Te and Po: value of Se.
\item[l] Atomic HF error with the tight functions (Po: none available), Ref.~\citenum{Sunaga2021}, Table~1.
\item[m] From the entries of the table; Gaunt and SCF convergence not included.
\end{tablenotes}
\end{threeparttable}
\end{table*}

\section{Conclusions}

Analytic CCSD(T) one-electron properties, with and without orbital relaxation, are now available in RELCCSD for
Hamiltonians with spin--orbit coupling and for all binary double groups. The (T) contributions enter the $\Lambda$
equations as two source terms and the densities as non-iterative corrections; the orbital response follows from one set of Z-vector equations. Agreement with DALTON for dipole and quadrupole moments, electric field gradients
and densities at the nuclei, and with finite-field derivatives for dipole moments, electric field gradients and the
parity-violating operator, establishes the implementation to the precision of the references.

For parity violation the main lesson is that, at the per cent level, unrelaxed (T) values cannot replace relaxed ones.
In \ce{H2O2} the orbital relaxation of CCSD is $+1.1\%$, of the same size as the relaxed triples correction, $-1.0\%$,
and of opposite sign. The unrelaxed triples correction varies smoothly along the torsion, but the orbital response to the (T) density is as large as the correction itself
($-0.9$ percentage points of CCSD for \ce{H2O2}, against $-1.0\%$ relaxed and $-0.1\%$ unrelaxed) and cancels most of
the relaxation of CCSD. The relaxed analytic
CCSD(T) value agrees with the four-component finite-field result of Thyssen and co-workers to 0.1\%, in a double-zeta
basis in which the triples correction is not yet converged ($-1.0\%$ against $-2.1\%$ in dyall.aae3z); for \ce{H2S2} their CCSD and CCSD(T) values are 3.6\% and 0.6\% larger than ours, for reasons that remain
open. Along the \ce{H2X2} series the relaxed triples correction reaches $-2.3\%$ for Po, and for
\ce{H2Te2} it is almost as large as the CCSD correlation contribution.
The Uehling
and Flambaum--Ginges potentials reduce $|\Epv|$ by 1.1--2.3\% for Se, Te and Po, as much as the triples,
and are additive to correlation and relaxation. Relaxed densities computed with a frozen core and deleted virtuals are accurate to a few $10^{-4}$ for
\ce{H2S2} with only S~1s frozen, but for \ce{H2Se2} freezing the $n-2$ shell costs $10^{-3}$, and correlating that shell requires the virtuals
up to about 1000~E$_h$; both are accounted for by a core increment computed in a smaller basis. The values for Se, Te
and Po are therefore relaxed values in the production window plus this increment, which is assumed to transfer between
basis sets. The Gaunt interaction, which the
Dirac--Coulomb Hamiltonian omits, reduces $|\Epv|$ by 11\% for \ce{H2O2}, five times the relaxed triples correction, and by 1.5--2.3\% for Se, Te and Po, as much as the triples or QED; for the heavier members the
four-component values exceed the earlier one-component estimates by up to a factor of two. The largest remaining uncertainties are the basis-set dependence of the triples correction, about 1\%, and, for Te, the
core increment; combined with the other estimates of Table~\ref{tab:budget}, they give 1.2--1.8\% for the final values.

With the relaxed CCSD(T) values of this work, corrected for core correlation, as reference, PBE0 remains the most accurate of the density functionals
tested in Ref.~\citenum{Sunaga2021}, but it overestimates $|\Epv|$ by 11--14\% from S to Te, two (Te) to three (Se) times the error
inferred from the CCSD references of Ref.~\citenum{Sunaga2021} for Se and Te, and for S to Te several times
the error of HF itself (at most 2.2\%). For \ce{H2Po2} most functionals
agree with CCSD(T) to a few per cent, because there correlation reduces $|\Epv|$ by 12.6\% (relaxed CCSD(T)).

The orbital relaxation can be extended in two directions. The rotations between correlated and uncorrelated spinors,
here accounted for by the core increment, can be added to the Z-vector equations, so that relaxed densities computed
with a frozen core and deleted virtuals become exact. The electron--positron rotations, negligible for parity violation (supplementary material, Section~S5),
carry the diamagnetic contribution to magnetic properties; including them, or with X2Cmmf the response of the decoupling
transformation, would extend relaxed CC densities to magnetic properties such as NMR shielding constants.

\section*{Supplementary Material}
See the supplementary material for the details of the implementation, the working equations in complex arithmetic,
the finite-field procedures, additional validation, restricted correlation spaces and the core increment, the
comparison of ExaCorr and RELCCSD, additional tables for the \ce{H2X2} series, and the geometries and basis sets.

\begin{acknowledgments}
The author is grateful to Trond Saue (Toulouse) and Ida-Marie H{\o}yvik (Trondheim) for their careful reading of the
manuscript and for their valuable comments and suggestions.
\end{acknowledgments}

\section*{Author Declarations}
\subsection*{Conflict of Interest}
The author has no conflicts to disclose.

\subsection*{Author Contributions}
\textbf{Gabriele Fabbro}: Conceptualization (lead); Methodology (lead); Software (lead); Validation (lead); Formal
analysis (lead); Investigation (lead); Data curation (lead); Visualization (lead); Writing -- original draft (lead);
Writing -- review \& editing (lead).

\subsection*{Use of LLMs}
The large language model Claude Opus 5.5 (Anthropic), through Claude Code, was used as an aid in this work: to assist in
the implementation of the CCSD(T) densities and of the orbital relaxation in RELCCSD, and to check the language of the
manuscript and supplementary material. It was used to speed up the implementation of a large number of terms. All
AI-assisted code and text were reviewed, edited and verified by the author, who takes full responsibility for the
content.

\section*{Data Availability}
The data that support the findings of this study are available within the article and its supplementary material. The
input and output files of all calculations will be deposited in a public repository (Zenodo) upon acceptance, and the
implementation will be part of a forthcoming DIRAC release.

\appendix

\section{CCSD densities and generalized Fock matrix}\label{app:gamma}
This appendix collects the closed-form CCSD densities and the expressions for $I_{xy}$ used in the implementation. Indices
that are repeated and do not appear on the left-hand side are summed over. The unrelaxed one-particle density
$\gamma_{pq}=\bra{\Phi_0}(1+\hat\Lambda)\,e^{-\hat T}a_p^\dagger a_q\,e^{\hat T}\ket{\Phi_0}$ is
\begin{subequations}\label{eq:gamma}
\begin{align}
\gamma_{ij}&=\delta_{ij}-\lambda^j_e\,t_i^e-\frac12\lambda^{jm}_{ef}\,t_{im}^{ef},\qquad
\gamma_{ai}=\lambda^i_a,\\
\gamma_{ab}&=\lambda^m_a\,t_m^b+\frac12\lambda^{mn}_{ae}\,t_{mn}^{be},\\
\gamma_{ia}&=t_i^a+\lambda^m_e\,t_{im}^{ae}-\lambda^m_e\,t_i^e\,t_m^a\notag\\*
&\quad-\frac12\lambda^{mn}_{ef}\,t_{in}^{ef}\,t_m^a-\frac12\lambda^{mn}_{ef}\,t_{mn}^{af}\,t_i^e .
\end{align}
\end{subequations}
These are Eqs.~(A17)--(A20) of Ref.~\citenum{Shee2016}, written with unrestricted sums and including the HF part; their
occupied--occupied and virtual--virtual blocks correspond to Eqs.~28 and 29 of Ref.~\citenum{Gauss1991}. The
non-separable two-particle density is the expectation value of the normal-ordered string,
\begin{equation}
\Gamma^{{\rm ns},rs}_{pq}=\bra{\Phi_0}(1+\hat\Lambda)\,e^{-\hat T}\{a_p^\dagger a_q^\dagger a_sa_r\}\,e^{\hat T}\ket{\Phi_0}.
\label{eq:Gns}
\end{equation}
Its blocks are those of Gauss and co-workers (Ref.~\citenum{Gauss1991}, Eqs.~30--35, which equal one quarter of
the symmetric part of $\Gamma^{\rm ns}$), rearranged here for convenience by contracting $\lambda$ with one amplitude first,
through the ring intermediate $M$ and pieces of the one-particle density of Eq.~\eqref{eq:gamma},
\begin{equation}
\begin{gathered}
M_{iajb}=\sum_{kc}\lambda^{ik}_{ac}\,t_{kj}^{cb},\qquad z_{ia}=\sum_{kc}\lambda^k_c\,t_{ki}^{ca},\\
m_{ij}=\sum_cM_{icjc},\qquad n_{ab}=\sum_kM_{kakb},\\
x_{cb}=\sum_k\lambda^k_c\,t_k^b,\qquad y_{kj}=\sum_c\lambda^k_c\,t_j^c .
\end{gathered}
\label{eq:Mmn}
\end{equation}
so that no block scales more steeply than a CCSD iteration. Here $m_{ij}=-2\gamma^{(2)}_{ji}$,
$n_{ab}=2\gamma^{(2)}_{ab}$, $x_{cb}=\gamma^{(1)}_{cb}$, $y_{kj}=-\gamma^{(1)}_{jk}$, and $z_{ia}$ is the $\lambda_1t_2$ term of
$\gamma_{ia}$, where the superscripts (1) and (2) mark the $\lambda_1$ and $\lambda_2$ parts of $\gamma$. The implementation
contracts the Hermitian part $\frac12[\Gamma^{rs}_{pq}+(\Gamma^{pq}_{rs})^*]$, which is, with summation over repeated indices
that do not appear on the left-hand side and $P(pq)g(p,q)=g(p,q)-g(q,p)$,
\begin{align}
\Gamma^{ij}_{kl}&=\frac14\Big[\lambda^{ij}_{ab}\tau_{kl}^{ab}+\lambda^{kl}_{ab}\tau_{ij}^{ab}\Big],\nonumber\\*
\Gamma^{cd}_{ab}&=\frac14\Big[\lambda^{ij}_{ab}\tau_{ij}^{cd}+\tau_{ij}^{ab}\lambda^{ij}_{cd}\Big],
\label{eq:G44}\\
\Gamma^{ab}_{ij}&=\frac12P(ij)P(ab)\Big\{\frac14\big[\lambda^{ij}_{ab}+\tau_{ij}^{ab}\big]+z_{ia}t_j^b
+\frac12x_{cb}t_{ij}^{ca}\nonumber\\*
&\quad+\frac12\tau_{ki}^{ab}y_{kj}-\frac14m_{lj}\tau_{li}^{ba}-\frac14n_{db}\tau_{ji}^{da}\nonumber\\*
&\quad-\frac12M_{ldia}\big(t_{lj}^{bd}+2t_l^bt_j^d\big)+\frac1{16}\big(\lambda^{kl}_{cd}\tau_{ij}^{cd}\big)\tau_{kl}^{ab}\Big\},
\label{eq:Goovv}\\
\Gamma^{ia}_{jk}&=P(jk)\Big[-\frac14\tau_{jk}^{ba}\lambda^i_b+\frac18\big(\lambda^{il}_{bc}\tau_{jk}^{bc}\big)t_l^a
-\frac14m_{ij}t_k^a\nonumber\\*
&\quad+\frac12M_{icja}t_k^c+\frac14\lambda^{jk}_{ab}t_i^b\Big],
\label{eq:Gooov}\\
\Gamma^{aj}_{ib}&=\frac12\big(h_{ibaj}+h_{jabi}\big),
\label{eq:Govvo}\\
h_{ibaj}&=\lambda^i_at_j^b+M_{iajb}-\lambda^{ik}_{ac}t_j^ct_k^b,\nonumber\\*
\Gamma^{bc}_{ia}&=P(bc)\Big[\frac14\lambda^j_a\tau_{ij}^{bc}+\frac18\big(\tau_{jk}^{bc}\lambda^{jk}_{ad}\big)t_i^d
+\frac14n_{ac}t_i^b\nonumber\\*
&\quad+\frac12M_{kaib}t_k^c+\frac14\lambda^{ij}_{bc}t_j^a\Big].
\label{eq:Govvv}
\end{align}
Equations~\eqref{eq:G44}--\eqref{eq:Govvv} are written for real quantities. In complex arithmetic the terms that stem from
$(\Gamma^{pq}_{rs})^*$ are complex conjugated: the second term of $\Gamma^{ij}_{kl}$, $\Gamma^{cd}_{ab}$ and
$\Gamma^{aj}_{ib}$, the $\lambda^{ij}_{ab}$ term of $\Gamma^{ab}_{ij}$, and the last term of $\Gamma^{ia}_{jk}$ and
$\Gamma^{bc}_{ia}$. The remaining blocks follow from antisymmetry and Hermiticity.

\paragraph{Generalized Fock matrix.} In the sum over $(p,r,s)$ that defines $I_{xy}$ in Eq.~\eqref{eq:I}, the three
indices run over the eight combinations of the classes $o$ and $v$; the combinations $ovs$ and $vos$ give equal terms and are
combined. Expressing the remaining blocks through $\Gamma^{rs}_{pq}=-\Gamma^{sr}_{pq}$ and
$\Gamma^{rs}_{pq}=(\Gamma^{pq}_{rs})^*$ (supplementary material, Table~S1) gives
\begin{align}
I_{xi}={}&\frac12\sum_{jkl}V^{jk}_{xl}\Gamma^{il}_{jk}+\frac12\sum_{jka}V^{jk}_{xa}\Gamma^{ia}_{jk}
+\sum_{jka}V^{ja}_{xk}\Gamma^{ja}_{ik}\notag\\*
&-\sum_{jab}V^{ja}_{xb}\Gamma^{bi}_{ja}
+\frac12\sum_{jab}V^{ab}_{xj}\Gamma^{ab}_{ij}\notag\\*
&+\frac12\sum_{abc}V^{ab}_{xc}\Gamma^{ab}_{ic},
\label{eq:Ixi}\\
I_{xa}={}&-\frac12\sum_{jkl}V^{jk}_{xl}\Gamma^{la}_{jk}+\frac12\sum_{jkb}V^{jk}_{xb}\Gamma^{ab}_{jk}
+\sum_{jbk}V^{jb}_{xk}\Gamma^{ak}_{jb}\notag\\*
&+\sum_{jbc}V^{jb}_{xc}\Gamma^{ac}_{jb}-\frac12\sum_{jbc}V^{bc}_{xj}\Gamma^{bc}_{ja}\notag\\*
&+\frac12\sum_{bcd}V^{bc}_{xd}\Gamma^{ad}_{bc}.
\label{eq:Ixa}
\end{align}
With all spinors correlated, all integrals belong to the classes $oooo$, $ooov$, $oovv$, $ovvo$, $ovvv$ and $vvvv$. In
complex arithmetic the blocks obtained by Hermiticity enter conjugated.

\bibliographystyle{aipnum4-2}
\bibliography{References}

\end{document}